\documentclass[journal]{IEEEtran}
\IEEEoverridecommandlockouts
\usepackage{csquotes}
\usepackage{tabularx}
\usepackage{threeparttable}
\usepackage{makecell}
\usepackage{array}
\newcolumntype{Y}{>{\RaggedRight\arraybackslash}X}

\usepackage{ragged2e}
\usepackage{cite}
\usepackage{amsmath,amssymb,amsfonts}
\usepackage{graphicx}
\usepackage{textcomp}
\usepackage{algorithm} 
\usepackage{algorithmic } 
\usepackage{xcolor}
\usepackage{float}
\usepackage{booktabs}
\usepackage{pifont}
\usepackage{tikz}
\usetikzlibrary{arrows.meta}
\usetikzlibrary{fit}
\usetikzlibrary{positioning}

\newcommand{\xmark}{\ding{55}}
\usepackage{multicol}

\newcommand{\added}[1]{{\color{black}#1}}

\begin{document}

\title{ Energy-Constrained 3D UAV Trajectory Optimization over Multi-Access Channels via Penalty Barrier Hybrid Action Deep RL}

\author{Gülfem Akpınar, Elif Tuğçe Ceran,
Melda~Yuksel,~\IEEEmembership{Senior Member,~IEEE}
\thanks{Authors are with the Department of Electrical and Electronics Engineering, Middle East Technical University, Ankara, 06800, Turkey, e-mail: \{gulfem.akpinar, elifce, ymelda\}@metu.edu.tr.}
}

\maketitle

\begin{abstract}
This paper aims to optimize the trajectory of a UAV for timely data collection from sensor groups randomly scattered across a designated area. The UAV collects data from each sensor group over a multiple access channel (MAC). It starts from and returns to the data center, navigating in three-dimensional (3D) space. The goal is to minimize the age of information (AoI) while accounting for the UAV's energy consumption. To achieve this, the UAV interacts with its environment to efficiently prioritize sensor groups, selecting the optimal sequence of visits and its subsequent locations. The problem is formulated as a constrained Markov decision process (CMDP) that incorporates states, hybrid actions (both discrete and continuous), transition probabilities, and rewards reflecting both utility and energy costs. Given the complexity of the problem and the uncertainty in transition probabilities,  the framework employs a deep reinforcement learning (DRL) approach utilizing a penalty-based policy gradient optimization.  Specifically, we propose a novel penalty barrier-based hybrid action policy optimization (PBHPO) policy with hybrid action spaces and a penalty-based optimization strategy. This scheme is also enhanced by $k$-means sensor grouping. This work significantly improves the efficiency of UAV-assisted data collection systems by integrating multi-access communication techniques with cutting-edge DRL algorithms, ensuring timely delivery of critical information in IoT applications.

\end{abstract}


\section{Introduction}

The widespread and growing use of Internet of Things (IoT) devices has introduced significant challenges in data collection and management. IoT applications such as smart agriculture, smart cities, traffic control, wearables, and healthcare increasingly rely on real-time data, emphasizing the need for timely and fresh information. To address this challenge, the age of information (AoI) concept has emerged as a critical performance metric for goal-oriented communication, quantifying the delay between data generation and its successful delivery to the intended recipient \cite{6195689}. As unmanned aerial vehicles (UAVs) become integral to modern wireless communication networks, they offer a flexible and efficient solution for data collection from distributed sensor nodes, particularly in environments where traditional methods struggle to maintain information freshness \cite{8119562}. UAVs possess unique advantages, including high mobility, low operational costs, and the ability to provide line-of-sight communication, enhancing reliable data transmission. Recent studies have explored various trajectory optimization strategies to minimize AoI in UAV-assisted data collection systems \cite{related5,related12,related7,related8,related9,related1,related2,related6,related11,9860437,related3,related4}. However, most previous studies fail to account for the complex interplay between UAV positioning, data freshness, and energy constraints.

 Minimum AoI through trajectory planning or communication scheduling is studied in \cite{related5,related12,related7,related8,related9,related1,related2,related6,related11,9860437,related3,related4}. These papers offer different solution approaches such as reinforcement learning (RL) algorithms \cite{related5},\cite{related12}, deep Q-network algorithms \cite{related7},\cite{related8}, \cite{related9}, policy gradient methods \cite{related1},\cite{related2}, \cite{related6},\cite{related11}, dynamic programming (DP) \cite{9860437},\cite{related3},\cite{related4}, and genetic algorithms \cite{related3}. Furthermore, some studies have incorporated energy constraints and multiagent systems to address different objectives such as minimizing the average AoI \cite{related5},\cite{related12}, \cite{related1}, \cite{9860437}, \cite{related3}, \cite{related4},  minimizing the expected weighted sum of AoI (EWSA)  \cite{related7}, \cite{related8}, \cite{related6}, \cite{related11}, maximizing harvested energy  \cite{related9}, or minimizing energy consumption \cite{related9},\cite{related11}.

Unlike the majority of studies  \cite{related12,related7,related8,related9, related1, related2,related6,related11, related3}, and \cite{related4} that focus on point-to-point communication, the papers \cite{related5} and \cite{9860437} investigate using a multi-access communication channel (MAC). The analysis in \cite{related5} assumes random communication durations without modeling information-theoretic transmission rates. The paper \cite{9860437} studies a MAC channel where a predetermined group of two sensors communicates simultaneously with the UAV. It proposes a method for identifying candidate hovering points on a two-dimensional plane for each group, specifically along the line connecting the two sensors within the group. The paper then determines suboptimal hovering points and a suboptimal visiting sequence for each group to minimize the maximum AoI along the trajectory, using DP.

{Recent studies have investigated AoI minimization in multi-UAV-assisted sensor networks using deep reinforcement learning.
In \cite{emami2023aoi}, a multi-agent PPO framework is proposed to jointly optimize UAV trajectories and data collection scheduling, demonstrating improved training stability over value-based methods.
More recently, an AI-enhanced mean-field resource allocation approach was introduced in \cite{emami2024age} to address scalability issues in dense multi-UAV AoI optimization. In \cite{lu2026joint}, a multi-agent DRL framework is developed to jointly optimize 3D UAV trajectory planning and channel selection for AoI minimization in multi-UAV-assisted IoT networks.
Similarly, \cite{jia2026gala} proposes a hierarchical DRL framework that coordinates UAV-device assignment and trajectory control while jointly considering AoI and UAV energy consumption. Compared to these works, our proposed penalty barrier-based hybrid action policy optimization (PBHPO) framework explicitly formulates the problem as an energy-constrained penalty barrier-based hybrid action policy optimization with hybrid discrete-continuous actions and incorporates a penalty barrier mechanism with dual critics to ensure stable constraint satisfaction while minimizing AoI.
}

In this paper, we address energy-efficient trajectory optimization for a UAV that communicates with sensors within randomly scattered groups through a multiple access channel, ensuring data is delivered in a timely manner. Unlike the approach in \cite{9860437}, where the UAV must visit the line segments connecting the sensors within each group, we allow the UAV to exhibit greater mobility, enabling it to maneuver within a designated three-dimensional (3D) space and subsequently return to the data center. This flexibility enables the UAV to conserve energy for small data loads by minimizing its movement, while for heavier data loads, the UAV can fly closer to the sensors to reduce data collection time. This approach introduces a large search space, making optimization-based methods such as dynamic programming impractical for finding an optimal solution. To address this, we propose deep reinforcement learning (DRL) algorithms to minimize AoI under energy constraints, benefiting from DRL's adaptability to the dynamic environment. Also, unlike \cite{9860437}, we do not assume that sensor groups are predetermined; instead, we apply $k$-means clustering to organize sensors before optimizing the UAV trajectory. 

Energy consumption is a critical consideration in UAV data collection \cite{related5, related11,related4}, as finite battery capacity limits operational time and range. Energy consumption also varies by movement type: ascending and descending require more energy due to gravity, hovering consumes a steady level of energy to maintain position, and horizontal movement depends on speed and aerodynamic drag \cite{10175052}. Thus, we incorporate a practical energy consumption constraint to simulate real-world conditions. 

The study in \cite{related1} models a 3D space and considers AoI as a performance metric. It incorporates wireless energy transfer from the UAV to sensors, facilitating communication. The minimization of the average AoI is achieved using the twin delayed deep deterministic policy gradient algorithm (TD3). Several other studies \cite{related12,related8,related9,related1} have also explored the energy consumed during communication. In contrast, \cite{related7} and \cite{related4} focus on the total flight energy associated with horizontal movement, while \cite{related11} analyzes both types of energy. {More recently, \cite{xie2026collaborative} considers multi-UAV AoI minimization by jointly accounting for propulsion and hovering energy, wireless power transfer, sensor clustering, and adaptive NOMA/OFDMA selection under an explicit energy budget.
The overarching objective of these studies is to account for the tradeoff between information freshness and energy consumption through different optimization or learning-based formulations.}

{{Table~\ref{tab:1} compares representative studies on UAV-assisted Age of Information (AoI) optimization across several methodological aspects, in addition to the optimization objective. The ``3D'' column indicates whether the UAV trajectory is optimized in three-dimensional space. ``Energy Model'' summarizes the adopted energy consumption model, including communication energy, flight energy, or a comprehensive 3D flight energy model. ``MAC'' indicates whether multiple access communication is considered. ``Action Space'' categorizes the decision variables of learning-based methods as discrete, continuous, or hybrid, with ``N/A'' denoting optimization-based methods without an RL action space. ``Energy Handling'' summarizes how energy is incorporated into the framework, including explicit hard constraints, weighted objectives, and the proposed penalty-barrier mechanism, with ``None'' indicating no explicit energy-aware constraint or objective. ``Critic'' reports the critic architecture used by RL methods, with ``N/A'' denoting optimization-based approaches without a critic network. Finally, ``Clustering'' indicates whether an explicit sensor-grouping algorithm is employed. As shown in Table~\ref{tab:1}, existing studies typically use either discrete or continuous action spaces and simplified energy models. In contrast, PBHPO combines hybrid discrete-continuous decision making with a realistic 3D propulsion energy model under explicit energy constraints.

}
}
{Motivated by the above limitations, we formulate the considered UAV-assisted data collection problem as an energy-constrained CMDP and develop a DRL-based solution tailored to the resulting decision-making problem. The main contributions of this work are summarized as follows:}
This paper aims to investigate the interactions between 3D location optimization, energy consumption, single user or multiple access communication and sensor groupings by introducing a novel trajectory design framework. The UAV prioritizes AoI reduction under energy constraints while navigating in a 3D environment. We exploit the potential of advanced communication schemes, namely MAC, to enhance the efficiency of data collection. Due to the large number of optimization variables present in the problem, conventional optimization techniques are inadequate to provide a  feasible solution in a reasonable time. Therefore, we frame the problem as a constrained Markov decision process (CMDP) and provide a DRL-based strategy that combines hybrid proximal \cite{fan2019hybridactorcriticreinforcementlearning} and penalty barrier-based policy optimization \cite{Dey_Dasgupta_Dey_2024} together. We also propose using a $k$-means clustering algorithm to initialize the sensor groups. The following list summarizes the primary contributions of this paper:

{
\begin{itemize}
  \item We demonstrate that MAC-based UAV–sensor communications significantly reduce the AoI compared to conventional sequential access, and we jointly design the UAV’s 3D trajectory and communication strategy to fully exploit this gain under realistic UAV mobility constraints.
  
  \item We introduce a realistic 3D UAV propulsion energy consumption model that captures the coupled effects of UAV weight, velocity, air density, and vertical maneuvering, leading to practical AoI–energy tradeoffs.
  
  \item We cast the AoI minimization problem under UAV energy constraints as a CMDP and establish a penalty barrier–based optimization framework that enables stable and constraint-compliant policy learning, even when operating without any prior knowledge of sensor locations.
  
  \item We propose a novel deep reinforcement learning algorithm, termed \textit{PBHPO}, which explicitly supports hybrid discrete–continuous action spaces and incorporates a $k$-means–based sensor grouping mechanism that yields efficient sensor groupings, making it well suited for practical UAV-enabled data collection.

\end{itemize}
}

To the best of our knowledge, this is the first work to optimize the UAV trajectory in a 3D space for minimum AoI under a realistic 3D energy consumption model for the UAV. We leverage both hybrid action spaces and the permeable penalty-based optimization approach. Through this exploration, our work contributes to optimizing UAV-assisted data collection systems, ensuring that the information transmitted from ground sensors reach the data center as timely as possible, ultimately paving the way for more reliable and responsive IoT applications. This solution approach presented in this paper can be easily extended to various problem settings with dynamic and constrained structures.
{
\begin{table*}[t]
\centering
\caption{{Comparison of representative UAV-assisted AoI optimization methods.}}
\vspace{-0.1in}
\label{tab:1}

\footnotesize
\setlength{\tabcolsep}{2pt}
\renewcommand{\arraystretch}{1}

\begin{tabularx}{\textwidth}{l c c c c c c c Y c}
\toprule
\textbf{Ref.} &
\textbf{3D} &
\textbf{Energy Model} &
\textbf{MAC} &
\textbf{Action Space} &
\textbf{Energy Handling} &
\textbf{Critic} &
\textbf{Clustering} &
\textbf{Objective} &
\textbf{Method} \\
\midrule

\cite{related5}
& \xmark
& --
& \checkmark
& Discrete
& None
& Single
& \checkmark
& Average AoI minimization
& DRL \\

\cite{related12}
& \xmark
& Comm.
& \xmark
& Hybrid
& \makecell{Hard\\constraint}
& Single
& \xmark
& Average AoI minimization
& DRL \\

\cite{related7}
& \xmark
& Flight
& \xmark
& Discrete
& \makecell{Hard\\constraint}
& Single
& \xmark
& EWSA minimization under energy constraints
& DQN \\

\cite{related8}
& \xmark
& Comm.
& \xmark
& Discrete
& \makecell{Hard\\constraint}
& Single
& \xmark
& EWSA minimization under energy constraints
& DQN \\

\cite{related9}
& \xmark
& Comm.+Flight
& \xmark
& Discrete
& \makecell{Hard\\constraint}
& Single
& \xmark
& AoI and flight-energy minimization;
energy harvesting maximization
& MADQN \\

\cite{related1}
& \checkmark
& Comm.
& \xmark
& Continuous
& None
& Single
& \xmark
& Average AoI minimization
& TD3 \\

\cite{related2}
& \checkmark
& --
& \xmark
& Continuous
& None
& Single
& \xmark
& Average AoI minimization
& SAC / AO \\

\cite{related6}
& \xmark
& --
& \xmark
& Continuous
& None
& Single
& \xmark
& EWSA minimization
& DDPG \\

\cite{related11}
& \xmark
& Comm.+Flight
& \xmark
& Continuous
& \makecell{Weighted\\objective}
& Single
& \checkmark
& EWSA and energy minimization
& TD3 \\

\cite{9860437}
& \xmark
& --
& \checkmark
& N/A
& None
& N/A
& \checkmark
& Average AoI minimization
& DP \\

\cite{related3}
& \xmark
& --
& \xmark
& N/A
& None
& N/A
& \xmark
& Average AoI minimization
& DP \\

\cite{related4}
& \xmark
& Flight
& \xmark
& N/A
& \makecell{Hard\\constraint}
& N/A
& \xmark
& Average AoI minimization
& DP \\

\cite{emami2023aoi}
& \xmark
& --
& \xmark
& Hybrid
& None
& Single
& \xmark
& Average AoI minimization
& MA-PPO \\

\cite{emami2024age}
& \xmark
& Comm.
& \xmark
& Hybrid
& None
& Single
& \xmark
& Average AoI minimization
& Mean-Field DRL \\

\cite{lu2026joint}
& \checkmark
& --
& \xmark
& Hybrid
& None
& V/Q
& \xmark
& Average AoI minimization
& ITPCS-DC \\

\cite{jia2026gala}
& \xmark
& Flight
& \xmark
& Hybrid
& \makecell{Weighted\\objective}
& Single/level
& \xmark
& AoI and energy minimization
& GALA \\

\cite{xie2026collaborative}
& \xmark
& \makecell{Flight+\\Hover+WPT}
& \makecell{NOMA/\\OFDMA}
& N/A
& \makecell{Hard\\constraint}
& N/A
& \checkmark
& Average AoI minimization under energy constraints
& HMDS+MCTO \\

\midrule

\textbf{This work}
& \checkmark
& \textbf{3D Flight}
& \checkmark
& \textbf{Hybrid}
& \textbf{Penalty-Barrier}
& \textbf{Dual}
& \checkmark
& \textbf{Average AoI minimization under energy constraints}
& \textbf{PBHPO} \\

\bottomrule
\end{tabularx}
\end{table*}
}

\section{System Model and Problem Formulation}
\label{sec:system}

\begin{figure}[t]
    \centering
    \includegraphics[width=1\linewidth]{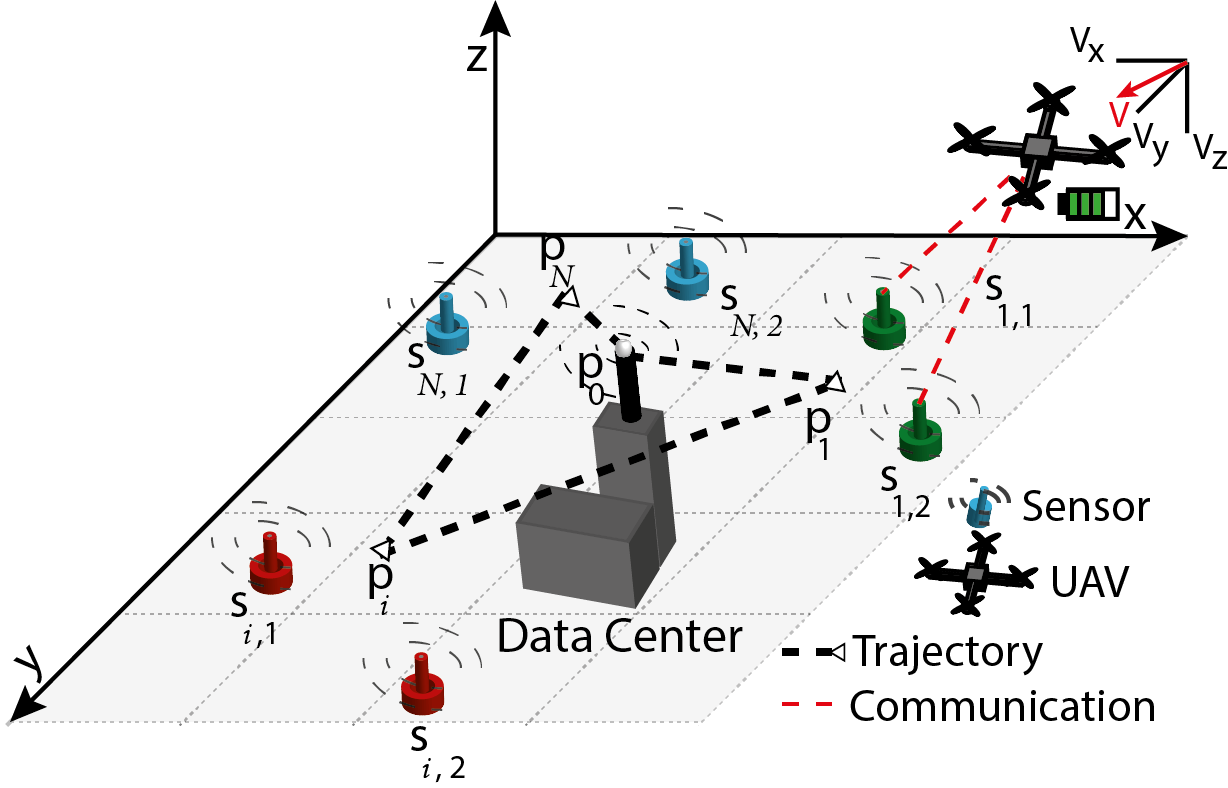}
    \caption{A demonstration of a UAV-enabled data collection system. The UAV takes off from the data center at $p_0$, goes through $p_1$, ..., $p_N$, and returns to the data center at $p_0$. During its flight, it collects the most recent sensing data from each sensor node $s_{i,j}$ $(i = 1, \ldots, N, j = 1,2)$. The UAV communicates with two sensors in each group simultaneously via a multiple-access channel.}
    \label{fig:1}
\end{figure}

 We consider a UAV-enabled data collection model operating under energy constraints. As shown in Fig.~1, the UAV visits sensor groups to collect data by hovering at a designated point near each group and then returns to the data center after completing all visits. Each group is assumed to consist of two sensors for multiple-access communication, with a predetermined grouping. Later in Section \ref{sec:clus}, we will utilize $k$-means clustering to form the groups.

We assume that the sensors are uniformly distributed in an area X by X meters. In addition, we assume that there are $2N$ sensors ($N$ groups). The sensor location for the $j$th sensor, $j\in\{1,2\}$ in the $i$th group, $i\in \{1,...,N\}, s_{i,j}$, is denoted as $p_{i, j}=(x_{i,j}, y_{i,j}, z_{i,j})$ where $x_{i,j}$, $y_{i,j}$, and $z_{i,j}$, denote coordinates in a 3D space. The hovering location of the UAV to collect data from group $i$ is denoted as $p_{i} = (x_i, y_i, z_i)$. The data center is located at $p_{0} = p_{N+1} = (x_{0}, y_{0}, z_{0})$, which is the initial and final points of the UAV's trajectory. UAV's trajectory is denoted as $\boldsymbol{\pi} = [p_{0}, p_{1}, ..., p_{N+1}]$.

\subsection{Communication Channel}
Each sensor $s_{i,j}$ has a packet of length $\tau_{i,j}$ bits. It is assumed that $\tau_{i,j}$ is large enough to support information-theoretic rates and completion time arguments presented in \cite{liu}. In multiple access channels, the communication rates of a group must satisfy
\begin{eqnarray}
    r_{\mathit{i},1} &\leq& C_{\mathit{i},1}({p}_{\mathit{i},1},p_{\mathit{i}}), \label{eq:1} \\
   r_{\mathit{i},2}&\leq& C_{\mathit{i},2}({p}_{\mathit{i},2},p_{\mathit{i}}),  \label{eq:2}\\
r_{\mathit{i},1}+r_{\mathit{i},2}&\leq &C_{\mathit{i}}({p}_{\mathit{i},1},{p}_{\mathit{i},2},p_{\mathit{i}}).    \label{eq:3}
\end{eqnarray}
Here $r_{i,1}$ and $r_{i,2}$ are the communication rates of $s_{i,1}$ and $s_{i,2}$ respectively. The single-user data rate of the line-of-sight communication link between the UAV and the ground sensor $s_{i,j}$ can be calculated as in \cite{cover}:
\begin{equation}\label{eq:4}
    C_{\mathit{i},\mathit{j}}\left ({p}_{\mathit{i},\mathit{j}},{p}_{\mathit{i}}\right )=B\mathrm{log}_{2}\left(  1+\frac{\beta P_{\mathit{i},\mathit{j}}}{{N}_{0}{d}^{2}\left( {p_{\mathit{i},\mathit{j}}},{p}_{\mathit{i}}\right )}\right),
\end{equation}
{where $C_{i,j}(p_{i,j},p_i)$ is the \emph{single-user} capacity (bits/s) of user $j$ in group $i$} and the sum rate of group $i$ is given as
\begin{equation}
    \label{eq:5}C_{\mathit{i}}({p}_{\mathit{i},1},{p}_{\mathit{i},2},p_{\mathit{i}})=B\mathrm{log}_{2}\left(  1+\sum_{k=1}^{2}\frac{\beta P_{\mathit{i},\mathit{k}}}{{N}_{0}{d}^{2}\left( {p_{\mathit{i},\mathit{k}}},{p}_{\mathit{i}}\right )}\right),
\end{equation}
\added{where $C_i(\cdot)$ denotes the \emph{two-user sum capacity} (bits/s) at the hovering point $p_i$ for the pair $(p_{i,1},p_{i,2})$.}

In \eqref{eq:4} and \eqref{eq:5}, the parameters are defined as follows: $B$ is the channel bandwidth, $\beta$ is the channel gain at a reference distance, ${N}_0$ is the noise power at the UAV, and $P_{i,j}$ represents the transmit power for sensor $j$ in group $i$. The function ${d}(a, b) = \left\|a-b\right\|$ is the Euclidean distance between points $a$ and $b$.

\begin{figure}[t]
    \centering
    \includegraphics[width=0.7\linewidth]{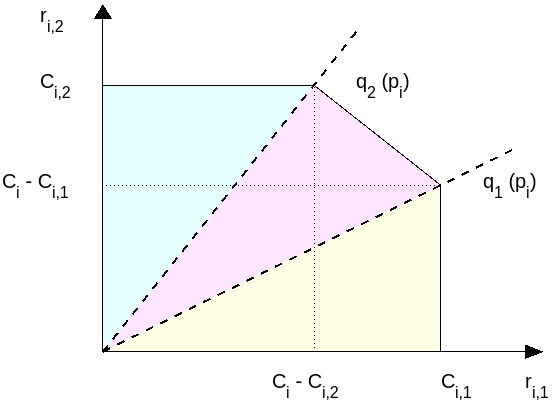}
    \caption{The capacity region for a two-user multiple access channel.}
    \label{fig:2}
\end{figure}

In this work, we explicitly adopt an information-theoretic multiple-access framework, and operate strictly within the MAC capacity region. This implies that the receiver employs either successive interference cancellation or joint decoding with capacity-achieving codes, enabling arbitrarily reliable decoding and, consequently, eliminating residual intra-group interference.

The pairwise grouping considered in this paper can be viewed as a proof of concept. It provides a clear and tractable setting to demonstrate the benefits of the proposed approach, while naturally lending itself to extensions with larger group sizes. 
{Specifically, for a \(K_i\)-user Gaussian MAC, the communication-time calculation can be formulated based on the \(2^K_i-1\) nonempty subset-sum constraints of the MAC capacity region \cite{el2011network}. The resulting formulation follows the same underlying principle as the two-user case, with the additional subset constraints determining the active communication bottleneck.}

In this study, our aim is to minimize the sum AoI. AoI is calculated as follows
\begin{equation}\label{eq:6}
    \Lambda_{i}\left( t \right)= \begin{cases}
    0 & \mathrm{if~} t< T_{i} \\
    t-T_{i}& \mathrm{otherwise} 
\end{cases} ,
\end{equation}
where $\Lambda_i(t)$ is the AoI of the $i$th group at time $t$ and $T_i$ is the data collection timestamp for the $i$th group. Therefore, $\Lambda_i(t)$ at time $t=T_{i+1}$ becomes  
\begin{equation}\label{eq:7}
    \Lambda_{i}(T_{i+1}) = t_i^{com} + t_{i,i+1}^{flight}.
\end{equation}
 Here, $t_i^{com}$ is the transmission time for the $i$th group and $t_{i,i+1}^{flight}$ is the flight duration from $p_{i}$ to $p_{i+1}$ which can be calculated as
\begin{equation}\label{eq:8}
   t_{i,i+1}^{flight} =  \frac{{d}\left(p_{i}, p_{i+1} \right)}{V},
\end{equation}
where $V$ is the velocity of the UAV. 

The MAC capacity is shown in Fig.~\ref{fig:2}. The values $q_1(p_{i})$ and $q_2(p_{i})$ are the slopes of the lines through the origin and the corner points of the MAC capacity region for a given UAV location $p_i$. Formally, they are defined as
\begin{equation}\label{eq:9}
    q_1(p_{i})=\frac{C_{i}\left ( p_{i,1}, p_{i,2}, p_{i} \right )-C_{i,1}\left ( p_{i,1}, p_{i} \right )}{C_{i,1}\left ( p_{i,1}, p_{i} \right )},
\end{equation}

\begin{equation}\label{eq:10}
   q_2(p_{i})=\frac{C_{i,2}\left ( p_{i,2}, p_{i} \right )}{C_{i}\left ( p_{i,1}, p_{i,2}, p_{i} \right )-C_{i,2}\left ( p_{i,2}, p_{i} \right )}.
\end{equation}
Then, the communication time can belong to three different cases, depending on the relation of the packet length ratio $\frac{\tau_{i,2}}{\tau_{i,1}}$ with $q_1(p_i)$ and $q_2(p_i)$.
It is calculated in \cite{9860437} as

\begin{equation}\label{eq:11}
t_i^{com}(p_i)=
\left\{
\begin{array}{@{}l@{\!}l@{}}
\frac{\tau_{i,1}}{C_{i,1}(p_{i,1},p_i)}
& \text{case 1: if }\frac{\tau_{i,2}}{\tau_{i,1}}\le q_1(p_i),\\[4pt]
\frac{\tau_{i,1}+\tau_{i,2}}{C_i(p_{i,1},p_{i,2},p_i)}
& \text{case 2: if }q_1(p_i)<\frac{\tau_{i,2}}{\tau_{i,1}}<q_2(p_i),\\[4pt]
\frac{\tau_{i,2}}{C_{i,2}(p_{i,2},p_i)}
& \text{case 3: if }\frac{\tau_{i,2}}{\tau_{i,1}}\ge q_2(p_i).
\end{array}
\right.
\end{equation}

{\added{Note that in case~1, the first user is the bottleneck, and its age determines the age of the group. Even when transmitting at its maximum rate $C_{i,1}(p_{i,1},p_i)$, this user requires the longest transmission time. During this interval, the second user can complete its transmission simultaneously, even at a rate lower than its own maximum $C_{i,2}(p_{i,2},p_i)$. In case~2, joint decoding is employed at the UAV, and the reception of both users' messages is completed at the same time. Case~3 is analogous to case~1, with the roles of the first and second users interchanged.}}

{\added{The objective to be minimized is the sum of the age terms defined for each group, together with the flight time incurred when moving from one group to the next.}} It is written as
\begin{equation}\label{eq:12}
    \Lambda(\boldsymbol{\pi})= \sum_{i=1}^{N}\Lambda_i(T_{N+1})=\sum_{i=1}^{N}\sum_{k=i}^{N}\left [ t_k^{com} + t_{k,k+1}^{flight}\right ].
\end{equation}

\added{Overall, the total age can be reduced through (i) parallel transmissions present in multiple access communication, and (ii) trajectory optimization.}

{The closed-form expression in \eqref{eq:11} applies specifically to the two-user Gaussian MAC. For larger sensor groups, the communication completion time is determined using the corresponding multi-user MAC capacity region and its nonempty subset sum rate constraints. The generalized communication-time expression directly replaces the two-user communication-time calculation used in the environment. The AoI objective and energy constraint formulation retain the same mathematical form regardless of group size.}

\added{
\begin{table*}[t]
\caption{Summary of System Model Parameters}
\vspace{-0.1in}
\label{tab:alphabetical}
\centering
\footnotesize
\setlength{\tabcolsep}{2pt}
\renewcommand{\arraystretch}{1}
\begin{tabular}{ll|ll}
\toprule
\textbf{Parameter} & \textbf{Definition} &
\textbf{Parameter} & \textbf{Definition} \\
\midrule
$B$ & Channel bandwidth &
$r_{i,j}$ & Data rate of sensor $j$ in group $i$ \\
$\beta$ & Channel gain at reference distance &
$s_{i,j}$ & Sensor $j$ in group $i$ \\
$C_{i,j}(p_{i,j},p_i)$ &
Single-user capacity between UAV and sensor $j$ in group $i$ &
$t_i^{com}$ & Communication time of group $i$ \\
$C_i(p_{i,1},p_{i,2},p_i)$ &
Two-user MAC sum capacity of group $i$ &
$t_{i,i+1}^{flight}$ &
Flight time from hovering point $p_i$ to $p_{i+1}$ \\
$d(p_{i,j},p_i)$ &
Euclidean distance between UAV and sensor $j$ in group $i$ &
$\tau_{i,j}$ & Packet length of sensor $j$ in group $i$ \\
$i$ & Group index &
$T_i$ & Data collection time of group $i$ \\
$j$ & Sensor index within a group &
$V$ & UAV velocity \\
$\Lambda_i(t)$ & AoI of group $i$ at time $t$ &
$X$ & Side length of square deployment area \\
$N$ & Number of sensor groups &
$x_i, y_i, z_i$ &
3D coordinates of UAV hovering point for group $i$ \\
$N_0$ & Noise power &
$x_{i,j}, y_{i,j}, z_{i,j}$ &
3D coordinates of sensor $j$ in group $i$ \\
$P_{i,j}$ & Transmit power of sensor $j$ in group $i$ &
$\pi$ & UAV trajectory \\
$p_i$ & UAV hovering location for group $i$ & $q_j(p_i)$ &
Slope of MAC capacity region boundary at $p_i$

\\
\bottomrule
\end{tabular}
\end{table*}}

\subsection{Energy Efficiency}\label{sec:energy}

To address practical constraints, we consider a UAV with a limited battery capacity, incorporating an energy constraint into the model. The UAV's battery capacity is assumed to be fixed and denoted as $\Gamma$. Without loss of generality, we assume the battery is fully charged at the start. To ensure operational feasibility, the UAV is required to complete its mission and return to the data center before depleting its battery.

A realistic 3D model for multi-rotor UAV power consumption is used. This power consumption model consists of three states, which are hovering, horizontal, and vertical flight. The parameters used in power calculations are as follows\cite{10175052}: $\delta$ is the profile drag coefficient, $\rho$ is the air density, $\varkappa$ is the rotor solidity, $A_r$ is the rotor disc area, $k$ is an incremental correction factor to induced power, $W$ is the UAV weight, $K$ is the thrust-to-weight ratio, $v_0$ is the mean rotor induced velocity in hover, $S_{FP_\|}$ is the fuselage equivalent flat plate area in horizontal status, $S_{FP_\bot}$ is the fuselage equivalent flat plate area in the vertical status, $M_r$ is the number of rotors. When the UAV is only hovering, the UAV's weight is covered by thrust; that's why thrust equals weight. Then, hovering power consumption can be calculated as\cite{Filippone}
\begin{equation}\label{eq:13}
    P_{bl}=\frac{W^{3/2}}{\sqrt{M_r\rho A_r}}K^{-3/2}\frac{\delta }{8}\varkappa.
\end{equation}
Here, $P_{bl}$ is the blade profile power required to overcome profile drag. The induced power required to overcome induced drag developed by creating the rotor thrust is called $P_{in}$ and is defined as \cite{Filippone}
\begin{equation}\label{eq:14}
    P_{in}=(1+k)\frac{W^{3/2}}{\sqrt{2M_r\rho A_r}}.  
\end{equation}
We can obtain the total hovering power consumption by combining \eqref{eq:13} and \eqref{eq:14} as in \cite{Filippone} and write
\begin{equation}\label{eq:15}
    P_{h}=P_{bl}+P_{in}.
\end{equation}
Two components of the velocity must be examined for a 3D model. Let $V_\|$ and $V_\bot$ denote the horizontal and the vertical velocities of the UAV, respectively, where $ V = \sqrt{(V_\bot^2 + V_\|^2)}$.

The forward flight of the UAV, which tilts with an angle $\alpha$, creates another drag to consider. After adding this drag, the forward motion power consumption for horizontal velocity can be calculated as\cite{Filippone}
\begin{equation}\label{eq:16}
    \begin{split} 
        P_\| =&\frac{3}{8}\sqrt{M_r}\delta \sqrt{\frac{W\rho A_r}{K}}\varkappa\left \| V_\| \right \|^2 +\frac{M_r}{2}S_{FP_\|}\rho \left \| V_\| \right \|^3
        \\&+ P_{in}\left [ \left ( \sqrt{1+\frac{\left \| V_\| \right \|^4}{4v_0^4}}-\frac{\left \| V_\| \right \|^2}{2v_0^2} \right )^{1/2}-1\right ].
    \end{split}
\end{equation}
For the vertical motion, we also need to consider whether the motion is ascending or descending, which adds a sign factor \cite{10175052}. UAVs have different maximum values for descending and ascending velocities. The variable $V_\bot$ is respectively equal to $V_{\bot_a}$ and $V_{\bot_d}$ for ascending and descending flights\cite{Filippone} and we have
\begin{equation}\label{eq:17}
    \begin{split}
         P_\bot=&\frac{1}{2}W\left \| V_\bot \right \| + \mathrm{sgn}(V_\bot)\frac{M_r}{4}S_{FP_\bot}\rho \left \| V_\bot \right \|^3\\ 
        &+\left ( \frac{W}{2}+\mathrm{sgn}(V_\bot)\frac{M_r}{4}S_{FP_\bot}\rho \left \| V_\bot \right \|^2 \right )\\&\sqrt{\left ( 1+\frac{\mathrm{sgn}(V_\bot)S_{FP_\bot}}{A_r} \right )\left \| V_\bot \right \|^2+\frac{2W}{M_r\rho A_r}}\\
        &+\left ( \mathrm{sgn}(\left \| V_\bot \right \| )-1\right )\frac{W}{2}\sqrt{\frac{2W}{M_r\rho A_r}}.
    \end{split}
\end{equation}
Summing all those equations \eqref{eq:15}, \eqref{eq:16}, and \eqref{eq:17} gives us the final model for 3D multi-rotor power consumption. Then, calculating energy is straightforward\cite{7888557}, and is written as 
\begin{equation}\label{eq:18}
        E_{total}(T_{N+1})= \sum_{i=0}^{N}\left[P_{h}t_i^{com}+ \left (  P_\|+P_\bot \right )t_{i,i+1}^{flight} \right].
\end{equation}
\subsection{Optimization Problem}
The primary goal of the UAV is to reduce the sum AoI subject to a constraint on its energy consumption. We ignore transmission energy because it is negligibly small compared to the energy consumed for flight. Therefore, we formulate the optimization problem as
\begin{eqnarray}\label{eq:19}
            \underset{\boldsymbol{\pi}}{\min} &&\Lambda(\boldsymbol{\pi}) \nonumber\\
            s.t.\quad E_{total}(T_{N+1})&\leq& \Gamma\nonumber \\
             p_{0} = p_{N+1} &=& (x_0,y_0,z_0)
\end{eqnarray}

The battery capacity, $\Gamma$, regulates the trade-off between energy consumption and AoI. A larger $\Gamma$ generally results in a lower total AoI. The constraint ensures that the UAV has sufficient energy to complete its tasks and return to the data center. The optimization problem in \eqref{eq:19} is non-linear, and its complexity rapidly grows with the number of sensors. In addition to its large state space,  minimizing the sum AoI under hard energy constraints is particularly challenging. Next, the problem is mapped to a constrained MDP framework and solved by PBHPO.











{
\begin{table*}[t]
\caption{Summary of Energy Consumption Parameters}
\vspace{-0.1in}
\label{tab:energy_alphabetical}
\centering
\footnotesize
\setlength{\tabcolsep}{2pt}
\renewcommand{\arraystretch}{1}
\begin{tabular}{ll|ll|ll}
\toprule
\textbf{Parameter} & \textbf{Definition} &
\textbf{Parameter} & \textbf{Definition} &
\textbf{Parameter} & \textbf{Definition} \\
\midrule
$\alpha$ & Forward flight tilt angle &
$P_{bl}$ & Blade profile power &
$S_{FP_\|}$ & Equivalent flat plate area (horizontal) \\
$A_r$ & Rotor disc area &
$P_\|$ & Power consumption (horizontal) &
$S_{FP_\bot}$ & Equivalent flat plate area (vertical) \\
$\Gamma$ & UAV battery capacity (energy constraint) &
$P_\bot$ & Power consumption (vertical)&
$v_0$ & Mean induced velocity in hover \\
$E_{total}(T_{N+1})$ & Total energy consumption over a mission &
$P_h$ & Hovering power consumption &
$V_\|$ & Horizontal velocity \\
$K$ & Thrust-to-weight ratio &
$P_{in}$ & Induced power &
$V_\bot$ & Vertical velocity \\
$k$ & Induced power correction factor &
$\delta$ & Profile drag coefficient &
$\varkappa$ & Rotor solidity \\
$M_r$ & Number of rotors &
$\rho$ & Air density &
$W$ & UAV weight \\
\bottomrule
\end{tabular}
\end{table*}}

\section{The Constrained Markov Decision Process}\label{sec:cmdp}
\begin{figure*}
    \centering
    \includegraphics[width=0.7\linewidth]{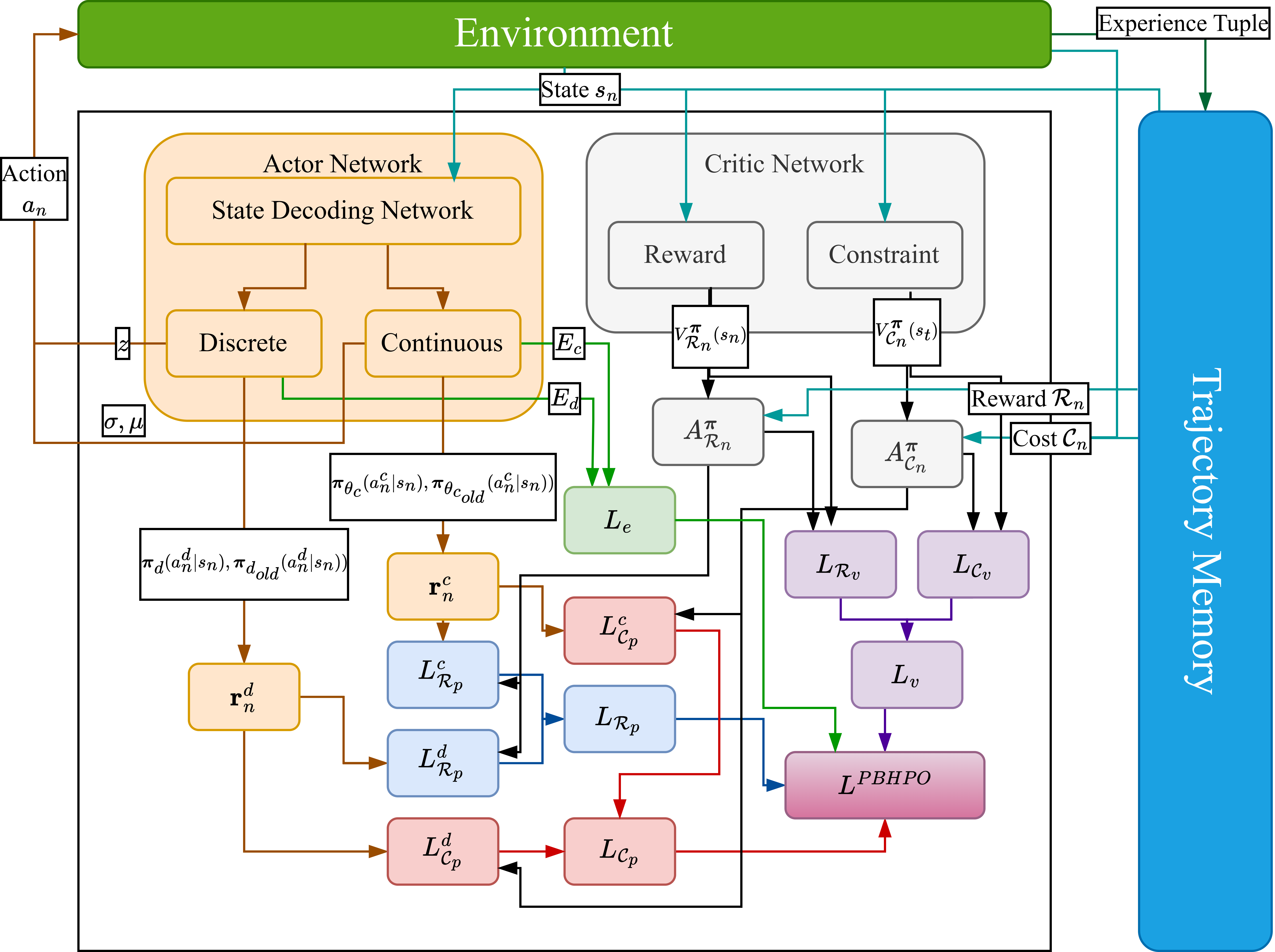}
    \caption{{Overall training procedure of PBHPO.
The actor generates hybrid discrete continuous actions from the observed state, while dual critics estimate reward and constraint values.
Experience tuples are stored in trajectory memory, and policy updates are performed via a penalty barrier PPO objective to ensure energy-aware AoI minimization.}}
    \label{fig:3}
\end{figure*}

 We model the UAV-assisted AoI minimization problem under energy constraints as an episodic CMDP with an uncountable state space, discrete and continuous action sets, transition probabilities, and associated rewards and costs. Each episode corresponds to a complete UAV mission, in which the UAV departs from the data center, visits $N$ sensor groups to collect data, and returns to the data center. Within episode $n$, the environment evolution is indexed by internal time step indices $l\in\mathcal{I} = \{0, 1, \ldots, N, N+1\}$, where $l=0$ denotes the initial state, indices $\{1,\ldots,N\}$ correspond to intermediate data collection steps, and index $N+1$ denotes the terminal state representing completion of the UAV trajectory.  The state space, reward, and action spaces are designed as follows.
 

 \noindent

\textbf{State space $\mathcal{S}$:} It includes any value that the agent can observe. In our case, the state at episode $n$ and internal step $l$, denoted by $s_{n,l}\in \mathcal{S}$,  includes UAV state $s^{uav}$ comprising the 3D locations of the UAV $(x,y,z)$ and the current time $t$, the sensor state $s^{sensor}$ comprising sensor locations $\{(x_{i,j},y_{i,j},z_{i,j})\}^{2,N}_{i=1,j=1}$ and the data packet lengths $\{\tau_{i,j}\}^{2,N}_{i=1,j=1}$ of each sensor, the data collection timestamp $\{T_i\}^{N}_{i=1}$ of the packet of each sensor group,  and the total energy $E$ consumed until that internal step $l$ in episode $n$. It can be written as
\begin{eqnarray}\label{eq:20}
    s_{n,l} &=&\left (  s^{uav}_{n,l}, s^{sensor}_{n,l},T_{n,l},E_{n,l}\right) \in \mathcal{S}.
    \end{eqnarray}

The state space $\mathcal{S}$ is continuous and high dimensional. {In the baseline setting, sensor locations are included in the observation space and are available to the learning agent. To further investigate a more practical deployment scenario, we also consider the case where prior sensor location information is unavailable, in which the sensor location coordinates, $s^{sensor}_{n,l}$, are removed from the observation space, thereby modifying the state representation in \eqref{eq:20}. Since the observation space changes, the PBHPO agent is retrained using the modified state representation, and separate policies are learned for the known and unknown location scenarios to ensure a fair comparison.}

\textbf{Action space $\mathcal{A}$:} The UAV's trajectory is defined by the UAV data collection points $[p_{1},...,p_{N}]$, which are selected from a continuous space, and their order $\Omega$, which takes into account the permutations of these data collection points, and is selected from a discrete space. To handle these hybrid actions, we define an action at episode $n$ as
\begin{eqnarray}  \label{eq:21}
        a_n &=&\left ( \Omega, p_{1},...,p_{N} \right) \in \mathcal{A}.
\end{eqnarray}
{The state and action space definitions extend naturally to larger sensor groups: the action space remains unchanged, as the UAV still selects one hovering location per group, while the state space grows with group size, including all $K$ sensor locations, except in the unknown location setting where only the transition dynamics change.}

\textbf{Reward:} The learning agent's objective and the way it should react to various states and actions are both outlined by the reward function. Our goal is to minimize the sum AoI, which is the amount of time that has passed from the moment the sensor data was generated and the moment the UAV returns to the data center. Thus, the episodic reward is defined as
\begin{equation}\label{eq:22}
    \mathcal{R}_n=-\sum_{i=1}^{N}\Lambda_i(T_{N+1}),
\end{equation}
where $s_n$ is the state and $a_n$ is the action taken at episode $n$, respectively.

\noindent \textbf{Cost:} The episodic cost is related to the total energy consumption and is given as
\begin{equation}\label{eq:cost}
    \mathcal{C}_n=E_{total}(T_{N+1}).
\end{equation}

{{CMDP Transition Probabilities:} The environment dynamics and state transition probabilities are induced by deterministic UAV motion and stochastic wireless channels. Although the agent selects a single action at the beginning of each episode, the environment evolves over internal indices as the selected trajectory is executed. Conditioned on the initial state $s_{n,0}$ and episode-level action $a_n$, the internal state sequence $\{s_i\}_{i=0}^{N+1}$ for an episode $n$ satisfies the Markov property and evolves according to
$P(s_{n,l+1} | s_{n,l}, a_n), \forall l=\{ 0, \ldots, N\}.$ These probabilities are governed by 
deterministic UAV motion and stochastic wireless channel statistics defined in detail in Section \ref{sec:system}.

Since the action $a_n$ is selected once per episode and executed until completion, the CMDP can be naturally formulated at the episode level. In the rest of the paper, we use $s_n$ to denote the initial state of episode $n$, equivalently written as $s_n \equiv s_{n,0}$, which represents the UAV at the data center with zero elapsed mission time and zero consumed energy, and AoI timestamps carried over from the previous episode (or reset at initialization).
When referring to the initial state of a generic episode, we use the notation $s_{0}$. The episodic CMDP admits an equivalent terminal transition $P(s_{N+1} | s_0, a_0)$, where $s_{N+1}$ is the terminal state. This transition marginalizes all intermediate dynamics and stochastic effects and is learned implicitly via environment sampling in the model-free setting, eliminating the need for explicit transition modeling.
}

The main goal of RL is to find a policy $\boldsymbol{\pi}$ that maximizes the total accumulated discounted reward, or $\emph{J}(\boldsymbol{\pi} )$, which is 
\begin{align}
    \emph{J}(\boldsymbol{\pi} )=\mathbb{E}_{\boldsymbol{\zeta} \sim \boldsymbol{\pi} }\left [ \sum_{n=0}^{\infty }\gamma ^n\mathcal{R}_n \right ] \\
     s.t. \quad \mathbb{E}_{\boldsymbol{\zeta}\sim \boldsymbol{\pi}}\left [\mathcal{C}_n\right ]\leq \Gamma . \nonumber
\end{align}
Here, the discount factor is $\gamma \in [0,1)$, $\boldsymbol{\zeta} \sim \boldsymbol{\pi}$ represents the trajectory sampled using the policy $\boldsymbol{\pi}$, and the discounted reward is defined across the infinite horizon. Then, the value function, Q-function, and the advantage function can respectively be defined as
\begin{eqnarray}
        \emph{V}^{\boldsymbol{\pi}}(s)&=&\mathbb{E}_{\zeta \sim \boldsymbol{\pi} }\left [ \mathcal{R}(\zeta )|s_0=s \right ]\\
        \emph{Q}^{\boldsymbol{\pi}}(s,a)&=&\mathbb{E}_{\zeta \sim \boldsymbol{\pi} }\left [ \mathcal{R}(\zeta )|s_0=s ,a_0=a\right ]\\
        \emph{A}^{\boldsymbol{\pi}}(s,a)&=&\emph{Q}^{\boldsymbol{\pi}}(s,a)-\emph{V}^{\boldsymbol{\pi}}(s)
    .
\end{eqnarray}

We model the value function $\emph{V}^{\boldsymbol{\pi}}(s)$ using the critic network, which estimates the expected return that starts at state ${s}$ and acts according to the policy. The advantage function $\emph{A}^{\boldsymbol{\pi}}(s, a)$ determines how much better an action is in a given state than a random action. We use $\emph{A}^{\boldsymbol{\pi}}$ for $\emph{A}^{\boldsymbol{\pi}}(s, a)$ for ease of notation.


Note that solving CMDPs with uncountable state and action spaces is challenging. Moreover, the action space consists of both discrete and continuous components due to the selection of the sensor group and the communication point, which further increases the problem complexity. To address these challenges, we propose an efficient DRL algorithm capable of solving CMDPs with hybrid action spaces. This method, termed PBHPO, is described in Section~\ref{sec: PBHPO}.

\section{Penalty Barrier-based Hybrid Action Policy Optimization}
\label{sec: PBHPO}

PBHPO is an extended version of proximal policy optimization (PPO)\cite{zhang2022penalizedproximalpolicyoptimization}. PPO falls within the category of policy gradient techniques for developing an agent's policy.  PPO switches between exploiting the environment to sample data and employing stochastic gradient ascent to optimize a surrogate objective function \cite{schulman2017proximalpolicyoptimizationalgorithms}. It excels in overseeing large areas and empowering agents to manage intricate settings with a wide range of activities, and thanks to its adaptability, it is suitable for a broad spectrum of RL challenges and application domains. \added{
Common PPO variants include trust-region-based policy optimization methods such as
TRPO \cite{schulman2015trustregionpolicyoptimization}, the clipped-surrogate PPO formulation
\cite{schulman2017proximalpolicyoptimizationalgorithms}, and several constrained extensions
that incorporate safety or resource limitations via penalty methods or Lagrangian
relaxation \cite{achiam2017constrainedpolicyoptimization, ray2019benchmarking}.
Among these, the clipped-surrogate PPO variant is particularly attractive as it avoids
second-order optimization while maintaining stable policy updates through probability
ratio clipping. In this work, we adopt the clipped-surrogate PPO formulation as the underlying
optimization backbone.}

However, PPO typically operates with either continuous or discrete action spaces in an unconstrained manner. To enable its application to energy-efficient UAV data collection optimization, we propose a novel extension called PBHPO. PBHPO solves the hybrid action space problem with hybrid proximal policy optimization (HPPO)\cite{fan2019hybridactorcriticreinforcementlearning} and constrained optimization with permeable penalty barrier-based policy optimization (P2BPO)\cite{Dey_Dasgupta_Dey_2024}. The key points of PBHPO are the sampling efficiency, stability, and simplicity. \added{Fig.~\ref{fig:3} illustrates the overall PBHPO framework, which is detailed below.} 
\subsection{Hybrid Action Policy}
\begin{figure}[t]
    \centering
    \includegraphics[width=1\linewidth]{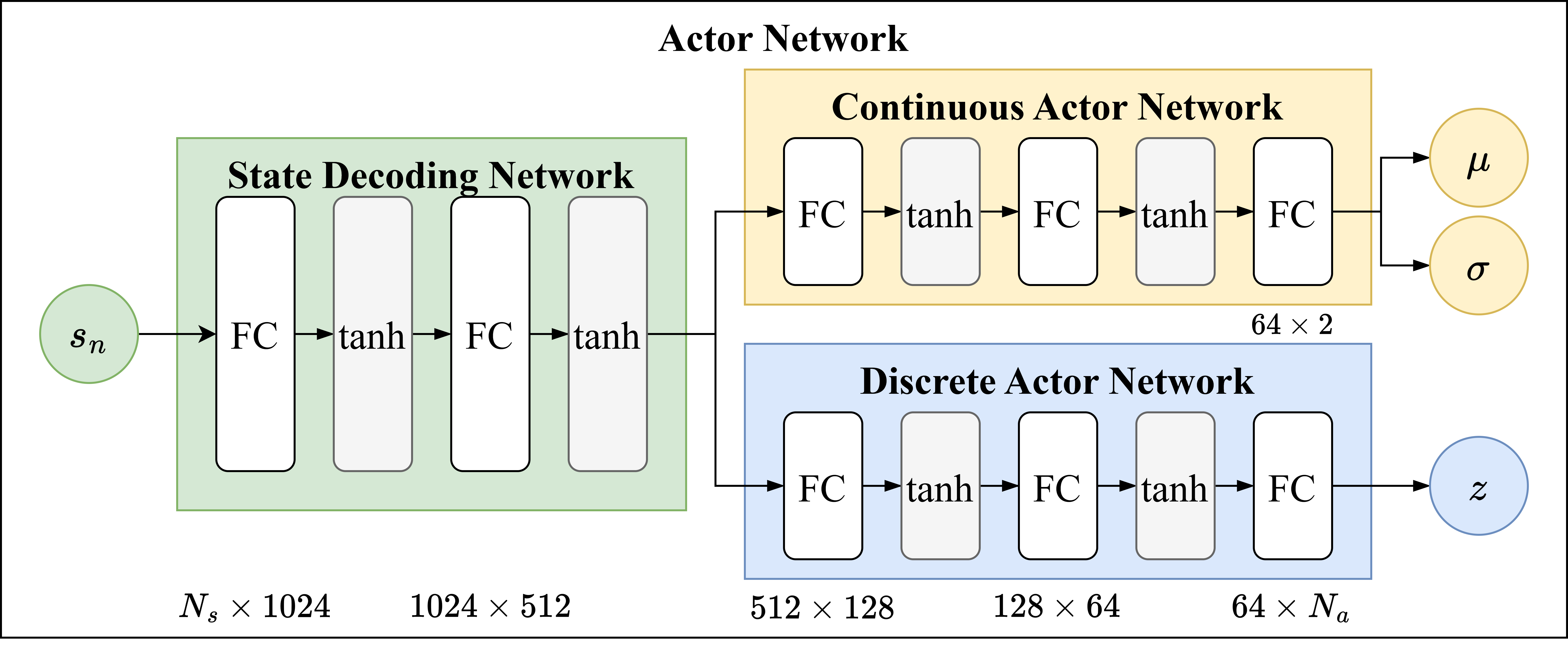}
    \caption{Actor network: The state decoding network provides input to the continuous and discrete actor networks, which predict $\sigma$ and $z$ respectively where $N_s$ and $N_a$ are the size of the state and action spaces.  The acronym FC indicates a fully connected layer.}
    \label{fig:4}
\end{figure}

{Hybrid action spaces are commonly handled by discretizing continuous actions or relaxing discrete actions into a continuous space, which may cause resolution loss or increased complexity \cite{xiong2018parametrized,li2022hyar}. In contrast, the proposed PBHPO preserves the discrete and continuous actions in separate policy branches based on HPPO \cite{fan2019hybridactorcriticreinforcementlearning}.} In particular, we propose to use the surrogate function from \cite{schulman2017proximalpolicyoptimizationalgorithms} and to divide it into continuous and discrete actions. To do that, the actor-network is composed of three parts, which are the state decoding network, the continuous actor-network, and the discrete actor-network that return continuous and discrete actions and their probabilities. The state decoding network is an intermediary between the state and the continuous and discrete actor networks. Continuous action distribution needs to be modeled as a normal distribution $N(\mu,\sigma^2)$ whose mean $\mu$ and standard deviation $\sigma$ are learned by a neural network. Discrete probabilities are modeled as a categorical distribution where each action’s probability is learned. The framework is given in Fig.~\ref{fig:4}. 

\subsubsection{{Discrete Action}} Discrete action policy loss, $L^d_{R_{p}}$, can be calculated as follows:
\begin{eqnarray}
   L_{\mathcal{R}_{p}}^d
  &=&\underset{s\sim \Delta^{\boldsymbol{\pi}'},a^d\sim\boldsymbol{\pi}'(s)}{\mathbb{E}}[\min\{\textbf{r}^d_n \emph{A}_{\mathcal{R}_n}^{\boldsymbol{\pi}'}, \nonumber\\
  && \mathrm{clip}(\textbf{r}^d_n ,1-\epsilon ,1+\epsilon ) \emph{A}_{\mathcal{R}_n}^{\boldsymbol{\pi}'}\}],
     \\\textbf{r}^d_n &=&\frac{\boldsymbol{\pi}_{d}(a_n^d|s_n )}{\boldsymbol{\pi}_{{d}}' (a_n^d|s_n )},
\end{eqnarray}
where $\boldsymbol{\pi}_{d}$ and $\boldsymbol{\pi}_{d}'$ are the new and old stochastic policies, $\textbf{r}^d_n$ is the ratio of the probabilities of the new policy over the old one, $\emph{A}_{\mathcal{R}_n}^{\boldsymbol{\pi}'}$ is the advantage function of the reward values that can be computed as in \eqref{eq:ad_re} and $\epsilon$ is the clipping factor.
\subsubsection{{Continuous Action}} Continuous action policy loss, $L^c_{R_{p}}$, can be calculated as follows:
\begin{eqnarray}
        L_{\mathcal{R}_{p}}^c&=&\underset{s\sim \Delta^{\boldsymbol{\pi}'},a^c\sim\boldsymbol{\pi}'(s)}{\mathbb{E}}[\min(\textbf{r}_n^c \emph{A}_{\mathcal{R}_n}^{\boldsymbol{\pi}'},\\& &\mathrm{clip}(\textbf{r}_n^c,1-\epsilon ,1+\epsilon ) \emph{A}_{\mathcal{R}_n}^{\boldsymbol{\pi}'}) ],\nonumber\\
    \textbf{r}_n^c &=&\frac{\boldsymbol{\pi}_{c}(a_n^c|s_n )}{\boldsymbol{\pi}_{{c}}' (a_n^c|s_n )}.
\end{eqnarray}
Here, $\boldsymbol{\pi}_{c}$ and $\boldsymbol{\pi}_{c}'$ are the new and old stochastic policies, $\textbf{r}^c_n$ is the ratio of the probabilities of the new policy over the old one. Thus, the first loss function is the sum of the discrete and continuous loss of the policy and given as
\begin{equation}
    L_{p}=L_{\mathcal{R}_{p}}^d+L_{\mathcal{R}_{p}}^c.
    \label{eq:policy_total}
\end{equation}

{In PPO, the Q-function is not explicitly used. Instead, we employ generalized advantage estimation (GAE)\cite{schulman2016gae} with $\gamma=0.95$ to reduce variance and stabilize training; the reward advantage is computed as follows,}
\begin{equation}\label{eq:ad_re}
\begin{split}
    \emph{A}_{\mathcal{R}_n}^{\boldsymbol{\pi}}=& -\emph{V}^{\boldsymbol{\pi}}_R(s_n )+\mathcal{R}_n+\gamma \mathcal{R}_{t+1}+... \\&+ \gamma^{M-n+1} \mathcal{R}_{n-1}+\gamma^{M-n} \emph{V}^{\boldsymbol{\pi}}_R(s_M), 
\end{split}
\end{equation}
where $\emph{V}_{\mathcal{R}_n}$ comes from the reward critic network and $M$ is the batch size. The value loss can also be constructed as a squared error loss, which can be written as 
\begin{equation}
    L_{\mathcal{R}_{v}}=(\emph{V}^{\boldsymbol{\pi}}_{\mathcal{R}_t}(s_n )-\emph{V}_{{\mathcal{R}}_n}^{targ })^2,
    \label{eq:34}
\end{equation}
where $\emph{V}_{{\mathcal{R}}_n}^{targ }$ is the target value calculated from the environment returns to determine how good the return is.
\added{\subsubsection{Discussion on Dual-Critic Design}\label{sec:dualcritic}

In CMDPs, constraints are often incorporated into the objective via a penalty term and evaluated using a single critic.
In this work, we adopt separate reward and constraint critics for improved learning stability and interpretability.

The AoI-based reward and the energy-consumption constraint exhibit significantly different scales, dynamics, and temporal characteristics.
Estimating both signals with a single critic may lead to gradient interference and biased value estimates.
By employing two critics, each network learns its corresponding value function more accurately, without being affected by scale mismatch. Moreover, the dual-critic design enables a clear separation between performance optimization and constraint satisfaction.
The reward critic focuses on maximizing the primary objective, while the constraint critic explicitly estimates the expected cumulative cost, allowing constraint information to be incorporated into the policy update in a structured manner.
This design improves convergence robustness, particularly in scenarios where constraint violations are sparse or highly non-stationary.}

\subsection{Constrained Optimization}

\begin{figure}[t]
    \centering
    \includegraphics[width=0.75\linewidth]{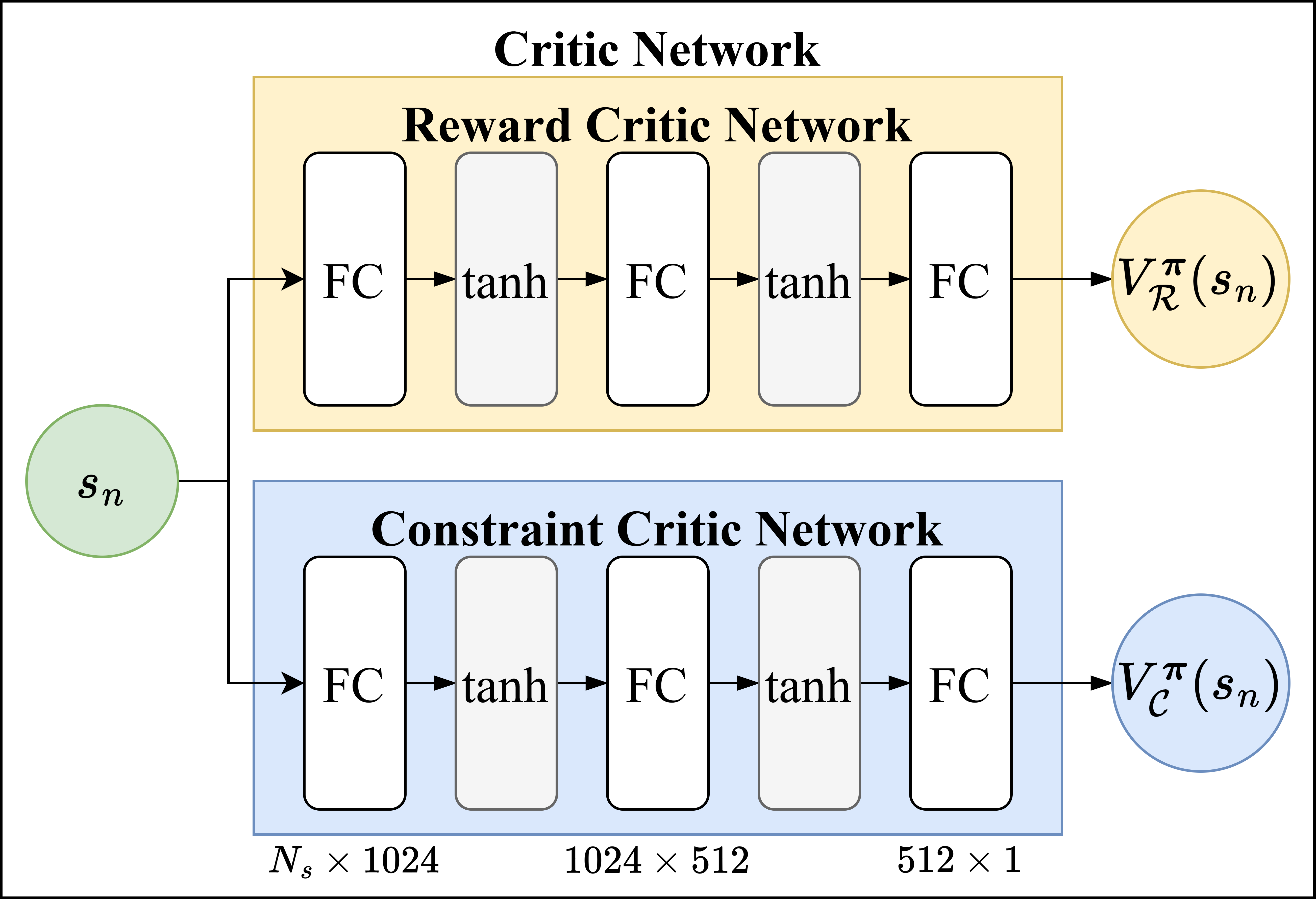}
    \caption{The critic network: The reward critic and constraint critic predict $V^{\boldsymbol{\pi}}_R(s_n)$ and $V^{\boldsymbol{\pi}}_C(s_n)$ respectively.}
    \label{fig:5}
\end{figure}

Another challenge is incorporating the energy constraint into the above model. To address this, we introduce an additional critic network, referred to as the constraint critic network, illustrated in Fig.~\ref{fig:5}, which evaluates the impact of each action on the energy consumed along a trajectory. In essence, this network represents the value function for the cost. {Meanwhile, the reward critic independently evaluates the AoI-based objective, allowing the energy constraint to be explicitly enforced during policy updates without embedding it into the reward function.} The performance quality of this approach depends on the initialization of the network and its update rate.

Note that CMDPs can also be solved via Lagrangian multiplier-based constrained optimization, whose performance is highly dependent on the initial value of the Lagrange multiplier and the update rate, and which suffers from inherent oscillation and cost overshoot. Another option is convex optimization-based methods, which require more computation time to calculate the inverse Fisher information matrix and second-order derivatives \cite{Dey_Dasgupta_Dey_2024}. Therefore, we use permeable penalty-based optimization to address the constrained reinforcement learning problem, offering an easily implementable method with minimal hyperparameter tuning \cite{Dey_Dasgupta_Dey_2024}.

Taking into account the discounted future state distribution $    \Delta^{\boldsymbol{\pi}}=\left ( 1-\gamma  \right )\sum_{n=0 }^{\infty}\gamma ^n \emph{P}\left(s_n=s|\boldsymbol{\pi}\right)$, the difference between the old and new policies $\boldsymbol{\pi}$ and $\boldsymbol{\pi}'$ can be defined as
\begin{equation}\label{}
    J_{\mathcal{C}_n}({\boldsymbol{\pi}'})-J_{\mathcal{C}_n}(\boldsymbol{\pi})=\frac{1}{1-\gamma}\underset{s\sim \emph{d}^{\boldsymbol{\pi}'},a\sim\boldsymbol{\pi}'(s)}{\mathbb{E}}\left [ \emph{A}_{\mathcal{C}_n}^{\boldsymbol{\pi}'}(s,a) \right ],
\end{equation}
where $J_{\mathcal{C}_n}(\boldsymbol{\pi})$ is the total accumulated discounted cost which is defined as 
\begin{equation}\label{}
    J_{\mathcal{C}_n}(\boldsymbol{\pi})=\mathbb{E}_{\zeta \sim \boldsymbol{\pi}}\left [ \sum_{n=0}^{\infty }\gamma ^n\mathcal{C}_n(s_n,a_t,s_{n+1}) \right ].
\end{equation}
Following \cite{achiam2017constrainedpolicyoptimization}, the constrained RL objective is 
\begin{equation}
\boldsymbol{\pi}=\underset{\boldsymbol{\pi}}{\mbox{argmax}}\underset{s\sim \Delta^{\boldsymbol{\pi}'},a\sim\boldsymbol{\pi}'(s)}{\mathbb{E}}\left [ \emph{A}_{R_n}^{\boldsymbol{\pi}'}(s,a)\right ]
\end{equation}
subject to
\begin{equation}\label{eq:gamma}
J_{\mathcal{C}_n}(\boldsymbol{\pi}')+\frac{1}{1-\gamma}\underset{s\sim \Delta^{\boldsymbol{\pi}'},a\sim\boldsymbol{\pi}'(s)}{\mathbb{E}}\left [ \emph{A}_{\mathcal{C}_n}^{\boldsymbol{\pi}'}(s,a) \right ]\leq\Gamma.
\end{equation}
Then, the goal is to find a policy $\boldsymbol{\pi}$ that minimizes $J_{\mathcal{C}_n}(\boldsymbol{\pi})$ to a certain point $\Gamma$. The constraint thus limits the feasible policies for CMDP. Rewriting the constraint \eqref{eq:gamma} in a more compact form, we have
\begin{equation}
(1-\gamma)\hat{J}_{\mathcal{C}_n}(\boldsymbol{\pi}')+\underset{s\sim \Delta^{\boldsymbol{\pi}'},a\sim\boldsymbol{\pi}'(s)}{\mathbb{E}}\left [ \emph{A}_{\mathcal{C}_n}^{\boldsymbol{\pi}'}(s,a) \right ]\leq 0,
\end{equation}
where $\hat{J}_{\mathcal{C}_n}(\boldsymbol{\pi}')=J_{\mathcal{C}_n}(\boldsymbol{\pi}')-\Gamma$. It always gives a penalty value for cost, but we aim to constrain the value and not to minimize it. The paper \cite{zhang2022penalizedproximalpolicyoptimization} proposes a first-order linear penalty function \eqref{eq:pen}. After adding discrete and continuous actions' effects separately, the objective function becomes
\begin{equation}\label{eq:pen}
    \begin{split}
         \phi _{\mathcal{C}_n}^{\boldsymbol{\pi}'}=&\underset{s\sim \Delta^{\boldsymbol{\pi}'},a\sim\boldsymbol{\pi}'(s)}{\mathbb{E}}[\max\{\textbf{r}_n^d \emph{A}_{\mathcal{C}_n}^{\boldsymbol{\pi}'},\\&\mathrm{clip}(\textbf{r}_n^d ,1-\epsilon ,1+\epsilon ) \emph{A}_{\mathcal{C}_n}^{\boldsymbol{\pi}'}\}
         +\max\{\textbf{r}_n^c \emph{A}_{\mathcal{C}_n}^{\boldsymbol{\pi}'},\\&\mathrm{clip}(\textbf{r}_n^c ,1-\epsilon ,1+\epsilon ) \emph{A}_{\mathcal{C}_n}^{\boldsymbol{\pi}'}\}+(1-\gamma)\hat{J}_{\mathcal{C}_n}(\boldsymbol{\pi}')].
    \end{split}
\end{equation}

To approach the function, the softplus function defined as $\mbox{softplus}(x,\omega)=\frac{1}{\omega}\ln\left ( 1+e^{\omega x} \right )$ is used, which is a smoother version of ReLU that is controlled by the parameter $\omega$. The higher the value of $\omega$, the more the function behaves like the rectified linear unit (ReLU). Thus, it controls the quality of the results between energy and AoI. After applying softplus, the loss of cost is defined as
\begin{equation}\label{}
    L_{\mathcal{C}}=\mbox{softplus}(\phi _{\mathcal{C}_n}^{\boldsymbol{\pi}'},\omega).
\end{equation}
GAE is used for this model. The advantage function of the cost values can be estimated as
\begin{equation}\label{eq:ad_cost}
\begin{split}
    \emph{A}_{\mathcal{C}_n}^{\boldsymbol{\pi}}=& -\emph{V}^{\boldsymbol{\pi}}_C(s_n )+\mathcal{C}_n+\gamma \mathcal{C}_{n+1}+... \\&+ \gamma^{M-n+1} \mathcal{C}_{n-1}+\gamma^{M-n} \emph{V}^{\boldsymbol{\pi}}_C(s_M) 
\end{split}
\end{equation}
where $\emph{V}_{\mathcal{C}_n}$ comes from the constraint critic network. \added{Equation~\eqref{eq:ad_re} defines the advantage function associated with the reward signal, while the constraint-related advantage is computed separately in \eqref{eq:ad_cost}.} Value loss can also be constructed as a squared error loss, which can be written as 
\begin{equation}
    L_{\mathcal{C}_{v}}=(\emph{V}^{\boldsymbol{\pi}}_{\mathcal{C}_n}(s_n )-\emph{V}_{{\mathcal{C}}_n}^{targ })^2,
\end{equation}
where $\emph{V}_{{\mathcal{C}}_n}^{targ }$ calculated from the returns of the environment. The overall objective that the model tries to optimize can be calculated as
\begin{equation}
L^{PBHPO}  =   -L_{p} + \lambda_1 L_{\mathcal{R}_{v}}-\lambda_2 L_{e}+L_{\mathcal{C}}   +\lambda_3 L_{\mathcal{C}_{v}},
        \label{eq:47}
   \end{equation}
where $L_e$ refers to entropy loss. The network as a whole gives us the learned policy, which includes probabilities of all possible actions for all possible states.

{\added{All operations described in this section collectively constitute Algorithm~\ref{algo:3},
which formalizes the proposed PBHPO framework.
For clarity, the same algorithmic procedure is also illustrated in Fig.~\ref{fig:3},
which provides a visual summary of the information flow and learning steps. At each decision step, the actor maps the observed state to a hybrid action consisting of discrete sensor-group ordering and continuous UAV motion control.
The environment feedback is evaluated by separate reward and constraint critics, and the resulting experience tuples are stored for advantage estimation.
All loss components are finally combined through a penalty barrier PPO objective, enabling stable learning under energy constraints.}}

\added{
The coefficients $\lambda_1$, $\lambda_2$, and $\lambda_3$ in \eqref{eq:47} determine the relative importance of the reward critic loss, entropy regularization, and constraint critic loss, respectively.
They are selected using a normalization-based heuristic: during early training, the empirical magnitudes of all loss components are monitored, and the coefficients are scaled so that each term contributes on a comparable order of magnitude to the total loss. 

Unless otherwise stated, we set $\lambda_1=0.5$, $\lambda_2=0.01$, and $\lambda_3=0.001$ in all numerical experiments.
We empirically observe that moderate variations (within one order of magnitude) around these values do not significantly affect convergence or final AoI performance. The reward critic loss, $\lambda_1$, dominates to ensure accurate AoI value estimation; entropy regularization, $\lambda_2$, provides early exploration while avoiding excessive randomness, which is undesirable in energy-constrained trajectory optimization; and the constraint critic loss, $\lambda_3$, stabilizes energy-constraint evaluation.

}
\subsection{Optimization for the Sensor Grouping}\label{sec:clus}

Incorporating an algorithm to determine the optimal sensor grouping significantly enhances scalability for scenarios involving a large number of sensors. We employ the $k$-means algorithm to group $2N$ sensors into $N$ clusters based on their locations. The algorithm is modified to ensure that each cluster contains exactly two sensors, aligning with the constraints of a two-sensor grouping requirement. The clustering process is performed during environment initialization.

The $k$-means algorithm begins by selecting $N$ random locations as initial centroids. It then assigns each sensor to the nearest centroid while ensuring that each cluster contains exactly two sensors. Once all sensors are assigned, the centroids are updated as the mean of the assigned sensor locations. This process iterates, reassigning sensors and recalculating centroids until convergence. Upon completion, the algorithm outputs $N$ clusters, each containing two sensors, along with their final centroids \cite{wu2012cluster}.

\subsection{2D Trajectory Optimization}
The proposed algorithm can be easily reduced to the scenario in which the UAV can only move in the $x$ and $y$ directions and has a fixed height. Then, state and action models can be modified as follows. In this case, the state includes the whereabouts of the UAV as $(x_i,y_i,z_i=h)$. Action space represents the data collection points of UAV $(p_{1},...,p_{N})$ where $p_i=\left [ x_i,y_i,h \right ]$ and their order $\Omega$.

\subsection{Hybrid Action Policy Optimization}
Without the energy constraint, we do not need a network to estimate how each action performs under the energy cost. Therefore, the critic network is constructed according to Fig.~\ref{fig:34}.

The objective function can be written as
\begin{eqnarray}
          L^{HPO}&=& -L_{p} + \lambda_1 L_{\mathcal{R}_{v}} -\lambda_2 L_{e}.
   \end{eqnarray}

\added{
\begin{table*}[t]
\setlength{\tabcolsep}{2pt}
\renewcommand{\arraystretch}{1}
\caption{Summary of DRL and CMDP Parameters}
\vspace{-0.1in}
\label{tab:5_alphabetical}
\centering
\footnotesize
\setlength{\tabcolsep}{6pt}
\renewcommand{\arraystretch}{1}
\begin{tabular}{ll|ll|ll}
\toprule
\textbf{Parameter} & \textbf{Definition} &
\textbf{Parameter} & \textbf{Definition} &
\textbf{Parameter} & \textbf{Definition} \\
\midrule
$a_n$ & Action taken at episode $n$ &
$L_p$ & Total policy loss &
$\textbf{r}^c_n$ & Probability ratio (continuous) \\
$P(a_n \mid s_n)$ & Prob. (density) of selecting $a_n$ at $s_n$ &
$L_{\mathcal{C}}$ & Cost penalty loss &
$\textbf{r}^d_n$ & Probability ratio (discrete) \\
$\mathcal{A}$ & Hybrid action space &
$L_{\mathcal{C}_v}$ & Cost critic loss &
$s_n$ & State at episode $n$ \\
$\emph{A}^{\boldsymbol{\pi}}(s,a)$ & Advantage function &
$L_{\mathcal{R}_v}$ & Reward critic loss &
$\mathcal{S}_{uav}$ & UAV state space \\
$\emph{A}_{\mathcal{R}_n}^{\boldsymbol{\pi}'}$ & Reward advantage (old policy) &
$M$ & Batch size &
$T$ & Data collection timestamp \\
$\emph{A}_{\mathcal{C}_n}^{\boldsymbol{\pi}'}$ & Cost advantage (old policy) &
$n$ & Episode index &
$\emph{V}^{\boldsymbol{\pi}}(s)$ & State value function \\
$\Delta^{\boldsymbol{\pi}}$ & Discounted state visitation distribution &
$N(\mu,\sigma^2)$ & Gaussian distribution &
$\emph{V}_{\mathcal{R}}$ & Reward critic value \\
$E$ & Total energy consumption &
$\boldsymbol{\pi}_{d}^{\star}$ & Trained discrete policy &
$\emph{V}_{\mathcal{R}}^{targ}$ & Target reward value \\
$\epsilon$ & PPO clipping parameter &
$V_{\mathcal{R}}^{\star}$ & Trained reward critic &
$\emph{V}_{\mathcal{C}}$ & Cost critic value \\
$\gamma$ & Discount factor &
$\Omega$ & Data collection order &
$\emph{V}_{\mathcal{C}}^{targ}$ & Target cost value \\
$\emph{J}(\boldsymbol{\pi})$ & Expected discounted return &
$\log P(a_n \mid s_n)$ & Log-probability &
$\omega$ & Softplus barrier parameter \\
$J_{\mathcal{C}}(\boldsymbol{\pi})$ & Expected discounted cost &
$\boldsymbol{\pi}$ & Stochastic policy &
$\sigma$ & Std.\ deviation of Gaussian policy \\
$\mathcal{S}$ & State space &
$\boldsymbol{\pi}_{c}$ & Continuous policy (new) &
$\mu$ & Mean of Gaussian policy \\
$\mathcal{S}_{sensor}$ & Sensor state space &
$\boldsymbol{\pi}_{c}'$ & Continuous policy (old) &
$\boldsymbol{\zeta}$ & Sampled trajectory \\
$L^c_{\mathcal{R}_p}$ & Continuous policy loss (reward) &
$\boldsymbol{\pi}_{d}$ & Discrete policy (new) &
$d_n$ & Episode termination indicator \\
$L^d_{\mathcal{R}_p}$ & Discrete policy loss (reward) &
$\boldsymbol{\pi}_{d}'$ & Discrete policy (old) &
$\eta$ & Learning rate \\
$L^{PBHPO}$ & Total PBHPO loss &
$\emph{Q}^{\boldsymbol{\pi}}(s,a)$ & Action-value function &
$\boldsymbol{\pi}_{c}^{\star}$ & Trained continuous policy \\
$L_e$ & Entropy loss &
$\mathcal{R}_n$ & Episode reward &
$V_{\mathcal{C}}^{\star}$ & Trained cost critic \\
$N_{\mathrm{upd}}$ & Number of gradient-based updates &
$N_s$ & Dimension of the state &
\\
\bottomrule
\end{tabular}
\end{table*}
}   
\subsection{Implementation}
We developed our method using the CleanRL GitHub repository\cite{Vwxyzjn}, which implements PPO\cite{schulman2017proximalpolicyoptimizationalgorithms}. We constructed two actors shown in Fig.~\ref{fig:4} and two critic networks shown in Fig.~\ref{fig:5}. One actor-network is for discrete actions, and the other is for continuous ones. Similarly, one critic network is for reward, and the other one is for cost functions. Similar to the PPO algorithm, our PBHPO algorithm iteratively samples trajectories and updates both the policy and critic networks. A detailed step-by-step description of the PBHPO algorithm is provided in Algorithm~\ref{algo:3}. Finally, we used Adam optimizer\cite{kingma2017adammethodstochasticoptimization} to solve our loss function and OpenAI's framework\cite{1606.01540} to construct our custom environment.

\subsubsection{Custom Environment for UAV-Assisted Data Collection Over Multi-Access Channel in 3D}

We created a custom environment that performs the tasks explained in the system model.

\paragraph{Initialize} The sensor locations are selected randomly $(x_{i,j},y_{i,j})$ where $x_{i,j}$ and $y_{i,j}$ are uniformly distributed, i.e., $x_{i,j} \sim U(0,X)$ and $y_{i,j} \sim U(0,X)$. Initializes packet lengths and the UAV's initial location (the center).

\paragraph{Step} The UAV takes action and moves accordingly. At each step, it communicates with the given sensor group. Returns the reward \eqref{eq:22}, the cost \eqref{eq:18}, and the resulting state \eqref{eq:20}. It checks whether the UAV returns to the data center and whether all packets are collected. Algorithm~\ref{algo:3} details each step of our learning algorithm and shows how to add $k$-means to PBHPO to select a better grouping of sensors.

The complexity of PBHPO is $O(N_s\times 1024\times 512\times N_{\mathrm{upd}}\times M)$ for training and $O(N_s\times 1024\times 512)$ for trajectory inference, where $N_{\mathrm{upd}}$ is the number of gradient-based updates, $M$ is the batch size, and $N_s$ is the search-space dimension.

\begin{algorithm}[t]\scriptsize
	\caption{PBHPO with Clustering}\label{algo:3}
	\hspace*{\algorithmicindent} \textbf{Input:} Discrete Policy Network ($\boldsymbol{\pi}_{d}$), Continuous Policy Network ($\boldsymbol{\pi}_{c}$), Reward Critic ($V^{\boldsymbol{\pi}}_{\mathcal{R}}$), Cost Critic ($V^{\boldsymbol{\pi}}_{\mathcal{C}}$)

	\begin{algorithmic}[1]
		\STATE Initialize network parameters, environment, and experience buffer
		\STATE Run $k$-means clustering on sensor points
		\STATE Observe initial state $s_0 = (\mathcal{S}_{uav}, \mathcal{S}_{sensor},T,E)$
		\FOR {$\text{each update step}$}
			\FOR {$n=1$ to $M$}
				\STATE Select action $a_n \sim \boldsymbol{\pi} (a_n \mid s_n)$, obtain probability $P(a_n | s_n)$
				\STATE Observe next state $s_{n+1}$, reward $\mathcal{R}_n$, done flag $d_n$
				\STATE Store transition $(a_n, s_n, \mathcal{R}_n, d_n, s_{n+1},\log P(a_n \mid s_n)$ in experience buffer
				\IF{$d_n$ is True}
					\STATE Reset environment, set $s_{n+1} \gets s_0$
				\ENDIF
			\ENDFOR
			\STATE Compute advantage estimates for reward $\{A_{\mathcal{R}_n}^{\boldsymbol{\pi}}\}_{n=1}^{M}$ and cost $\{A_{\mathcal{C}_n}^{\boldsymbol{\pi}}\}_{n=1}^{M}$
			\FOR {each training batch}
				\STATE Update penalty parameter $\xi_{i,k}$
				\STATE Compute discrete and continuous ratios $r^c_n$, $r^d_n$
				\STATE Compute entropy losses $L_{e}^c, L_{e}^d$ and total loss $L_{e}$
				\STATE Compute policy losses for reward $L_{\mathcal{R}_{p}}^c, L_{\mathcal{R}_{p}}^d$ and constraint $L_{\mathcal{C}_{p}}^c, L_{\mathcal{C}_{p}}^d$
				\STATE Compute total reward policy loss $L_{\mathcal{R}_{p}}$ and constraint policy loss $L_{\mathcal{C}_{p}}$
				\STATE Compute value losses $L_{R_v}, L_{C_v}$ and constraint loss $L_{\mathcal{C}}$
				\STATE Compute total loss $L^{PBHPO}$
				\STATE Update networks: 
				\STATE $\quad$ $\boldsymbol{\pi}_{d}$ (Discrete Policy), $\boldsymbol{\pi}_{c}$ (Continuous Policy)
				\STATE $\quad$ $V^{\boldsymbol{\pi}}_{\mathcal{R}}$ (Reward Critic), $V^{\boldsymbol{\pi}}_{\mathcal{C}}$ (Cost Critic)
				\STATE Perform gradient update using ADAM optimizer
			\ENDFOR
		\ENDFOR
        
\hspace*{\algorithmicindent}
\textbf{{Output:}} {Trained discrete policy $\boldsymbol{\pi}_{d}^{\star}$, trained continuous policy $\boldsymbol{\pi}_{c}^{\star}$, trained reward critic $V_{\mathcal{R}}^{\star}$, and trained cost critic $V_{\mathcal{C}}^{\star}$}
	\end{algorithmic}
\end{algorithm}
\subsection{Practical Implementation in UAV Systems}
\begin{figure}[t]
    \centering
    \includegraphics[width=0.9\linewidth]{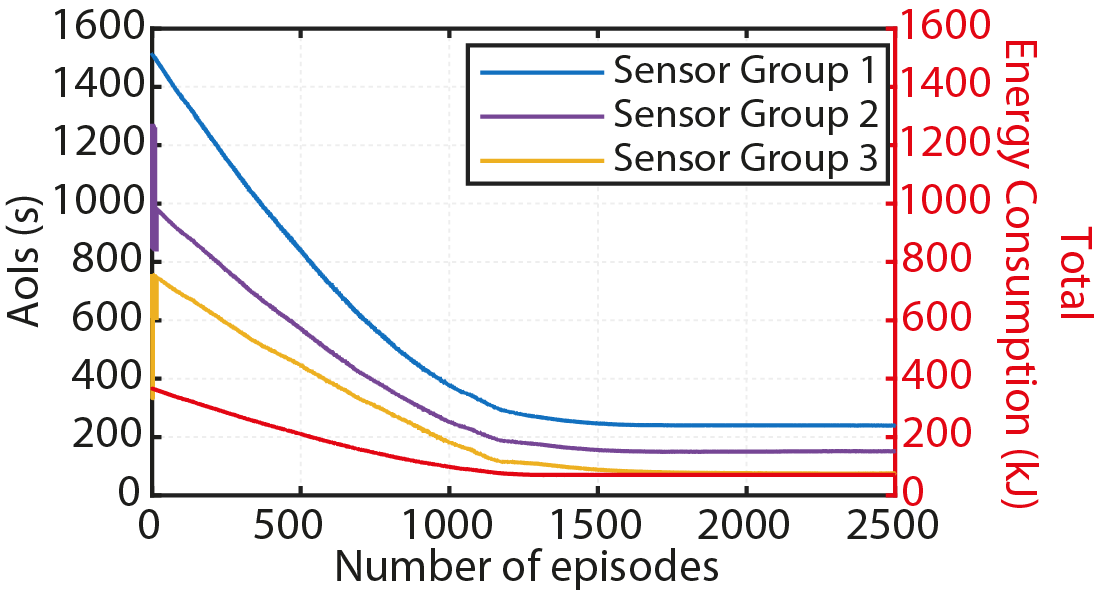}
    \caption{{Training convergence of PBHPO when packet lengths $\tau$ is 32 kbits and energy constraint is 65 kJ in 3D.}}
    \label{fig:converge}
\end{figure}

\added{
A data center employs a high-fidelity OpenAI~Gym-style simulation of the UAV-sensor environment to train the proposed PBHPO algorithm entirely offline.
After training, the learned actor and critic network weights are deployed on the UAV for inference only, avoiding the safety and computational feasibility challenges of online learning.
At the beginning of each mission (episode), the UAV performs a single forward pass of the policy network to determine the complete data collection strategy, including the visiting order of sensor groups and the corresponding hovering locations, i.e., the entire trajectory is planned at once.
During flight, the UAV strictly follows this precomputed trajectory and does not perform any online training or replanning.

As illustrated in Fig. 6, training converges in approximately $2000$~episodes (about $1$~hour on an NVIDIA RTX~4090 GPU).
The one-shot trajectory inference requires fewer than $2\times10^{5}$~FLOPs and completes within approximately $0.1$~ms, which is well within the computational capabilities of embedded processors such as the NVIDIA Jetson~TX2.
During execution, the UAV only updates its AoI and energy states using onboard telemetry; sensor locations may be known a priori or treated as unknown and handled implicitly by the proposed PBHPO.
}

\section{Benchmark Policies}\label{sec:bench}

In this section, we describe the benchmark policies and provide their computation complexities. 

\begin{figure}[t]
    \centering
    \includegraphics[width=1\linewidth]{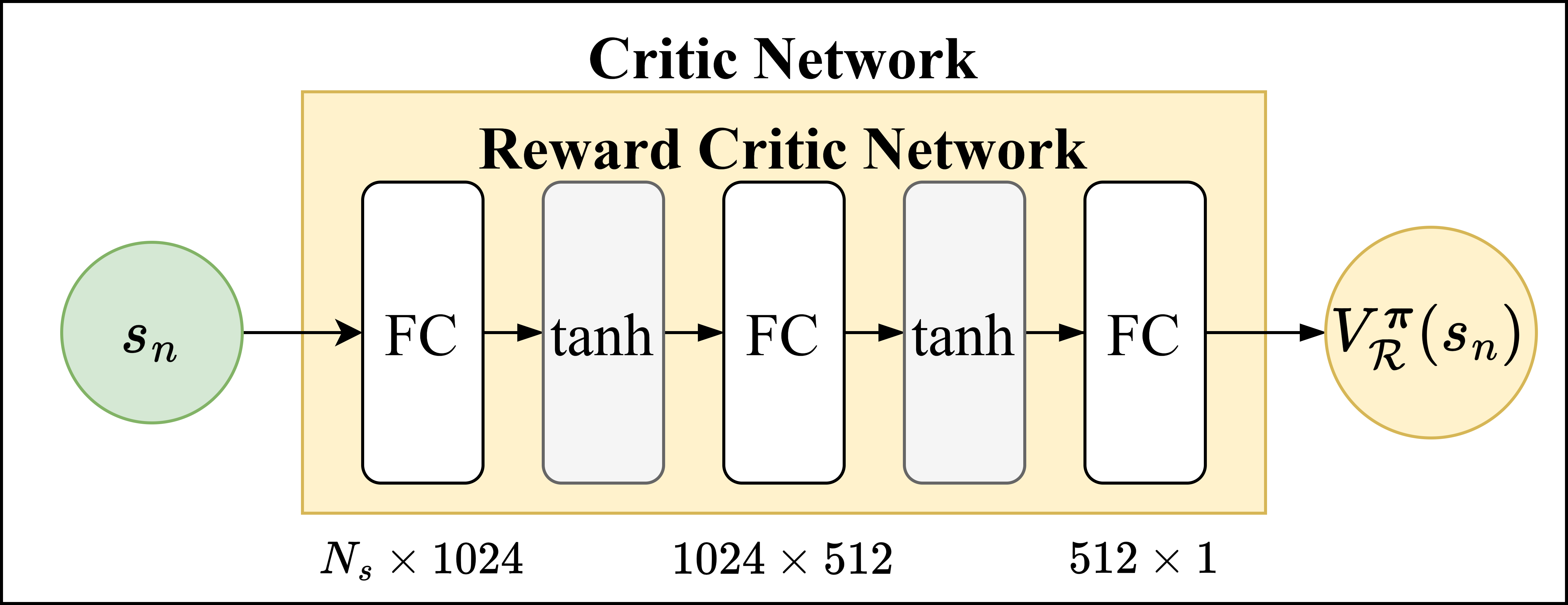}
    \caption{The critic network: The reward critic uses fully connected layers (FC) with tanh activations to predict the value function $V_r(s_t)$.}
    \label{fig:34}
\end{figure}
\subsection{Communication with a Single Sensor}
This method, which is proposed in \cite{related3}, finds the minimum average AoI under the condition that the UAV hovers over each sensor while communicating with it. DP is used to find the optimal trajectory that minimizes the average AoI. The complexity of the algorithm is $O((4N)^4)$. {\added{Note that the comparison of this benchmark with the proposed scheme is fair, as both methods consider the age terms of all $2N$ sensors.}}

\subsection{The MAC-Optimal Scheme}\label{sec:1}
The MAC-optimal scheme\cite{9860437} calculates \eqref{eq:11} for the line segment between two sensors in a group. On that line, there can be three points that can minimize the communication time, which are the intersection of cases 1,2 and cases 2,3 in \eqref{eq:11}; and the minimum point of Case 2. After finding the locations with the minimum communication time for all sensor groups, the scheme finds the optimal trajectory over all these locations using DP. The complexity of the algorithm is $O((2N)^4)$.
\subsection{The Path-Length-Optimal Scheme}\label{sec:2}
The path-length-optimal\cite{9860437} method finds the shortest path for the UAV under the condition that the UAV must hover over a point on the line segment joining the sensors in a group.  The UAV communicates with the sensor group through MAC. The method checks all permutations over groups. This optimization problem can be solved using $\mathrm{fmincon}$ in MATLAB or any non-linear optimizer. The complexity of the algorithm is $O({(N\times N_{cp})^2})$ where $N_{cp}$ refers to the number of candidate points on the discretized line segment.
\subsection{MAC-Optimal Location With Time Sharing}\label{sec:3}
In MAC-optimal location with time sharing\cite{9860437}, the UAV hovers on the same MAC-optimal location as described in Section \ref{sec:1}, but communication takes place via time-sharing. Within a group, sensors transmit their data sequentially. If the second sensor in a group transmits the first, the communication delay for each sensor becomes
\begin{eqnarray}
        t^{com}_{i,1}(p_i)&=& \frac{\tau_{i,1}}{C_{i,1}(p_i)} + \frac{\tau_{i,2}}{C_{i,2}(p_i)},\label{eq:plo1}\\
         t^{com}_{i,2}(p_i)&=& \frac{\tau_{i,2}}{C_{i,2}(p_i)}.\label{eq:plo2}
    \end{eqnarray}
The complexity of the algorithm is $O((2N)^4)$.
\subsection{Path-Length-Optimal Location With Time Sharing}
This method\cite{9860437} uses the same path-length optimal UAV locations described in Section \ref{sec:2}, but communication takes place serially. The communication time for each sensor is calculated as in  \eqref{eq:plo1} and \eqref{eq:plo2}. The complexity of the algorithm is $O({(N\times N_{cp})^2})$.
\subsection{Exhaustive Search}
In this method, all points on the line segment between the two sensors in each group are considered. In simulations, a sufficiently large number of points on these line segments and all group orders are considered. After calculating all possible combinations, the method selects the trajectory with the minimum average AoI. The complexity of the algorithm is $O(\frac{(N)^2}{2}\times N_{cp}^{N})$. Note that, this method only considers the points on the line segment joining the sensors in a group. 
\begin{table}[t]
\setlength{\tabcolsep}{2pt}
\renewcommand{\arraystretch}{1}
\caption{Computational Complexity Comparison}
\vspace{-0.1in}
\label{tab:3}
\centering
\footnotesize
\setlength{\tabcolsep}{6pt}
\renewcommand{\arraystretch}{1}
\begin{tabular}{l c c}
\toprule
\textbf{Method}  & \textbf{Computation} \\
\midrule
MAC-Optimal \cite{9860437} 

& $O((2N)^4)$ \\

Path-Length-Optimal \cite{9860437} 

& $O((N\,N_{cp})^2)$ \\

MAC-Optimal with Time Sharing \cite{9860437} 

& $O((2N)^4)$ \\

Path-Length-Optimal with Time Sharing \cite{9860437} 

& $O((N\,N_{cp})^2)$ \\

Single-User DP \cite{related3} 

& $O((4N)^4)$ \\

Exhaustive Search 

& $O(N_{cp}^N)$ \\

\textbf{Proposed PBHPO} 

& $O(N_s\times 1024\times 512)$ \\
\bottomrule
\end{tabular}
\end{table}

\section{Numerical Results}
\label{results}

In this section, we evaluate the performance of the proposed PBHPO algorithm across various scenarios, including different packet lengths and energy constraints, and compare its effectiveness against benchmark policies. For all results, we assume the packet lengths $\tau_{i,j}=\tau, \forall i,j$. The implementation parameters are given in Table \ref{tab:2}. 
\begin{table}[t]
\setlength{\tabcolsep}{2pt}
\renewcommand{\arraystretch}{1}
\caption{Implementation Parameters}
\vspace{-0.1in}
\label{tab:2}
\centering
\begin{tabular}{ll|ll|ll}
\toprule
\textbf{Param.} & \textbf{Value} &
\textbf{Param.} & \textbf{Value} &
\textbf{Param.} & \textbf{Value} \\
\midrule
$B$ & 200 kHz &
$\rho$ & 1.168 kg/m$^3$ &
$v_0$ & 6.325 m/s \\

$\beta$ & $-60$ dB &
$\varkappa$ & 0.045 &
$S_{FP_\|}$ & 0.009 m$^2$ \\

$N_0$ & $-90$ dB &
$A_r$ & 0.214 m$^2$ &
$S_{FP_\bot}$ & 0.377 m$^2$ \\

$\tau$ & 32 kbits &
$\omega$ & 100 &
$M_r$ & 4 \\

$V_\|$ & 15 m/s &
$z_0$ & 100 m &
$K$ & 0.001195 \\

$V_{\bot_a}$ & 6 m/s &
$k$ & 0.11 &
$X$ & 2000 m \\

$V_{\bot_d}$ & 3 m/s &
$W$ & 20 N &
$P_{i,j}$ & 0.1 W \\ 

$\delta$ & 0.011 & $x_0$ & 1000 m  & $y_0$ & 1000 m \\
\bottomrule
\end{tabular}
\end{table}

\begin{figure}[t]
    \centering
    \includegraphics[width=0.88\linewidth]{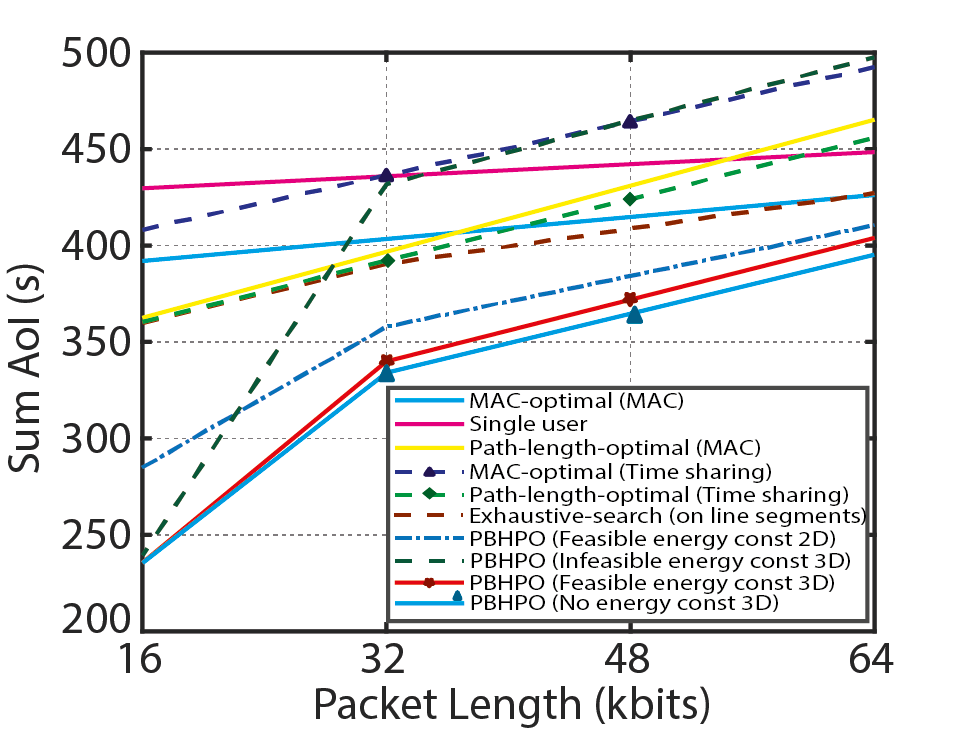}
    \caption{Sum AoI of different algorithms for different packet lengths $\tau$ from 16 to 64 kbits. PBHPO is used without k-means. All groupings are optimal.}
    \label{fig:8}
\end{figure}

Fig.~\ref{fig:8} illustrates the performance of the proposed PBHPO algorithm versus different packet lengths. In the figures, ``No Energy Constraint'' refers to the unconstrained algorithm, which optimizes the sum of AoI without any energy constraints. ``Feasible Energy Constraint'' indicates the performance of the PBHPO method under a viable energy consumption constraint. Conversely, ``Infeasible Energy Constraint'' represents scenarios with extreme energy limitations, where the UAV cannot collect data from all sensors without violating the energy constraint. The feasible energy constraint is calculated as $\mbox{Feasible Energy Constraint} = \frac{\mbox{max} + \mbox{min}}{2}$, where min and max values are shown in Fig.~\ref{fig:6}. The min and max values are 40 kJ and 47.5 kJ for $\tau =$ 16 kbits; 55 kJ and 77.5 kJ for $\tau =$ 32 kbits; and 65 kJ and 89 kJ for 48 kbits; and 84.5 kJ and 95.5 kJ for 64 kbits. We observe that PBHPO significantly improves upon all benchmark policies, which are grouped optimally to compare the best results. Note that the exhaustive search method searches for the optimal data collection points on the line segments joining the sensors in each group in 2D. However, the PBHPO results are shown for both 2D and 3D, both significantly improve upon exhaustive search in 2D. Also note that single user communication performs quite poorly. This allows data collection to exploit the wide range of reliable wireless communication while freely optimizing the UAV trajectory in 3D to minimize AoI. As expected, as packet length increases, the sum AoI increases. 

\begin{figure}[t]
    \centering
    \includegraphics[width=.85\linewidth]{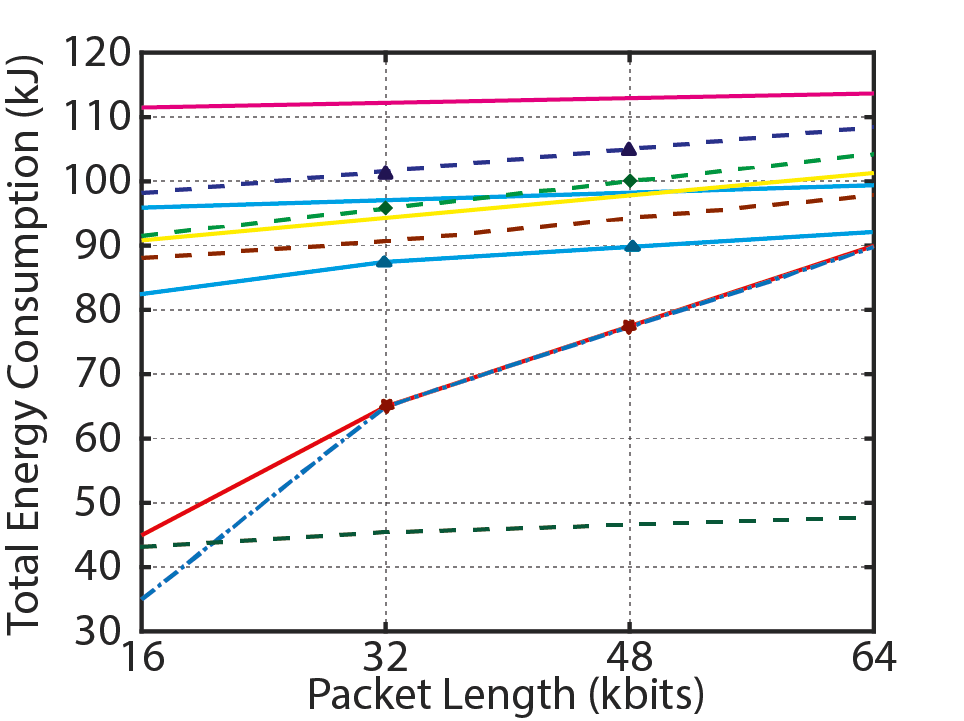}
    \caption{Energy consumption comparison of different algorithms for different packet lengths $\tau$. PBHPO is used without k-means. All groupings are optimal. The legend is the same as Fig.~\ref{fig:8} but omitted to avoid obscuring the curves.}
    \label{fig:8_2}
\end{figure}



Fig.~\ref{fig:8} further demonstrates that under infeasible energy constraints—when energy limitations exceed the model’s operational threshold—the total AoI increases sharply. In such scenarios, the UAV is forced to remain stationary at the data center, resulting in degraded system performance and significantly higher AoI compared to cases with feasible energy constraints, where the battery capacity allows for both task execution and return to the data center.

Fig.~\ref{fig:8_2} illustrates the energy consumption of the proposed algorithms in comparison with benchmark policies across varying packet lengths. As the packet length increases, energy consumption also rises due to the extended time required to complete the UAV’s trajectory. Among the evaluated methods, PBHPO achieves the lowest energy consumption, as anticipated, owing to its training objective of minimizing energy usage down to a predefined threshold $\Gamma$.

Fig.~\ref{fig:6} shows the change in the energy consumption and the sum of the AoI of the sensors when the energy constraint is set to different values. When the energy constraint is tight, the total AoI increases as a trade-off. We set $\tau$ to 32 kbits to observe a wider range of constraints because the communication time is insignificant when $\tau$ is small. Thus, the UAV does not want to move much to achieve smaller AoI and energy consumption.
\begin{figure}[t]
    \centering
    \includegraphics[width=0.85\linewidth]{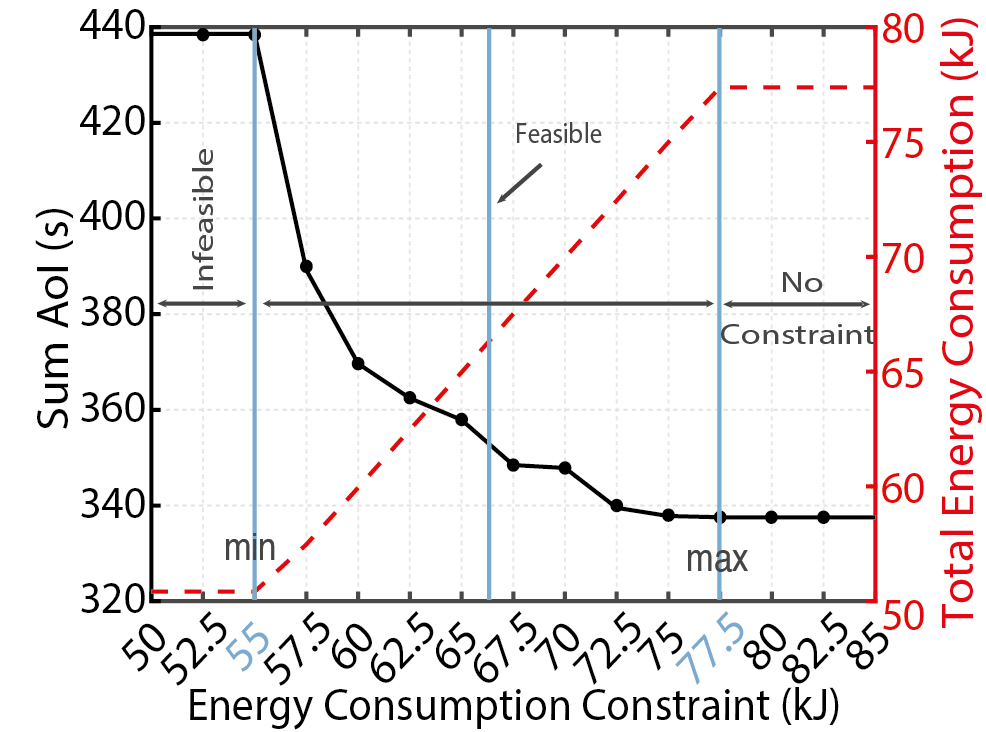}
    \caption{Sum AoI and total energy consumption vs. different energy constraints $\Gamma$ from 50 to 85 kJ for packet length $\tau=$ 32 kbits in 3D using PBHPO without k-means.}
    \label{fig:6}
\end{figure}

\begin{figure}[t]
    \centering
    \includegraphics[width=1\linewidth]{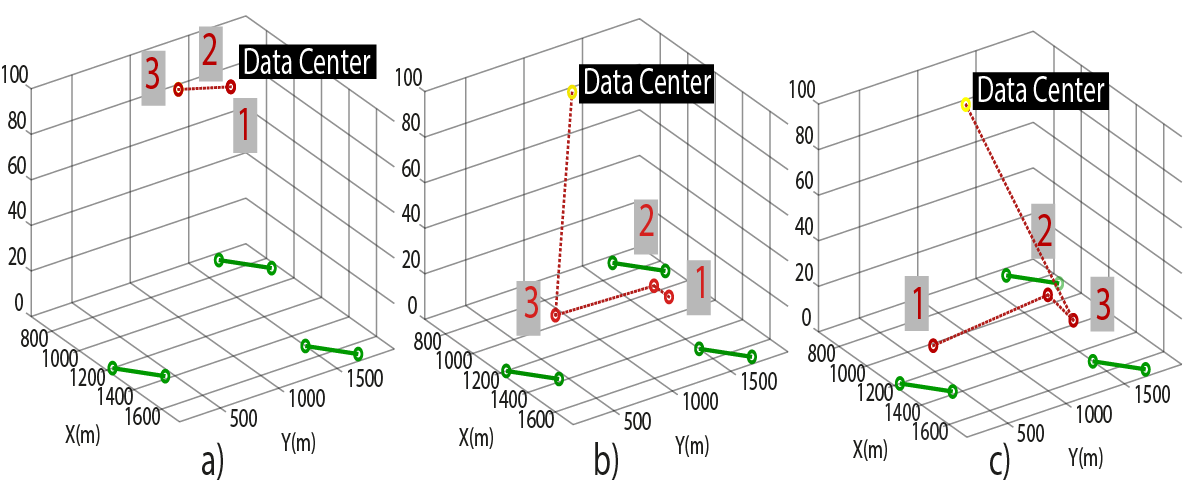}
    \caption{PBHPO trajectories for different energy constraints (infeasible, feasible, no energy constraint) with packet length $\tau =$ 32 kbits in 3D with optimal groupings and known sensor locations.}
    \label{fig:7}
\end{figure}

The resulting trajectories are shown in Fig.~\ref{fig:7}. 
The green dots represent the sensors; each group is connected to a line in the figure. The red line illustrates the UAV's trajectory, and the numbers represent the communication orders. The energy constraint increases from Fig.~\ref{fig:7}(a) to (c), respectively, from 55 kJ to 77.5 kJ. We can see that energy consumption plays a more significant role when the UAV has a smaller battery capacity. The agent decides not to approach the sensor groups while communicating. The AoI increases as the energy constraints are reduced. The reason is that the UAV tries to make fewer moves to shorten its trajectory, thereby conserving energy to a certain extent. After some threshold of 77.5 kJ for Fig.~\ref{fig:6}, it reaches the optimal point for the joint optimization of AoI and energy consumption. At the other end (when the constraint is too large), the agent can move freely without considering energy optimization, since AoI optimization already yields lower energy consumption than the given constraint allows.

\begin{figure*}[t]
\centering
\begin{minipage}[t]{0.45\textwidth}
    \centering
    \includegraphics[width=0.9\linewidth]
    {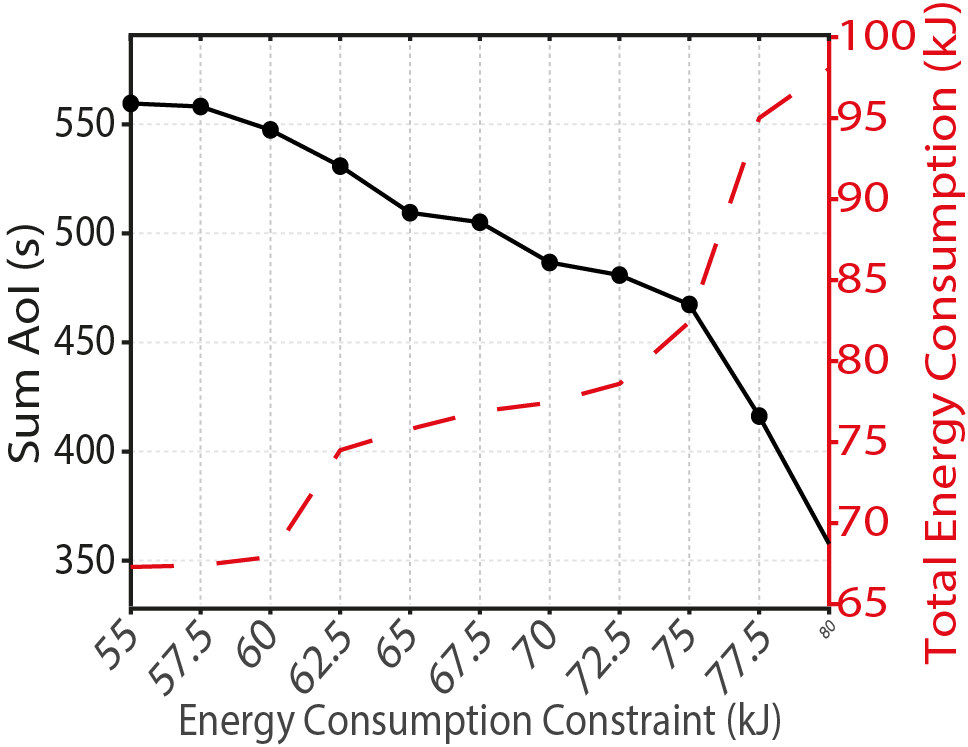}
    \par\smallskip
    {\small (a) Discretization-based variant}
\end{minipage}
\hfill
\begin{minipage}[t]{0.45\textwidth}
    \centering
    \includegraphics[width=0.9\linewidth]
    {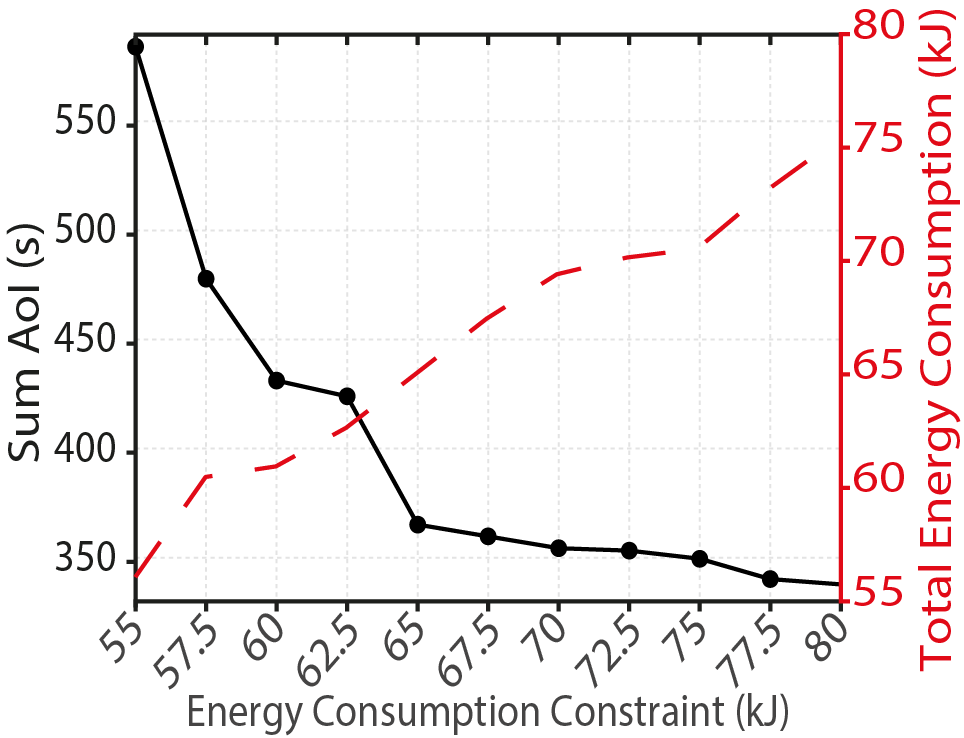}
    \par\smallskip
    {\small (b) Continuous-relaxation-based variant}
\end{minipage}
\caption{{Sum AoI and energy consumption versus $\Gamma$ for
$\tau=32$ kbits using two alternative hybrid-action handling
strategies: (a) discretization of the continuous actions and (b)
continuous relaxation of the discrete actions. The discretization parameter is set to $\mathrm{div}=4000$ over the 2000 m spatial range.}}
\label{fig:action_ablation}
\end{figure*}

{
To assess the contribution of the hybrid action design, we conduct an ablation study comparing PBHPO against two penalty-barrier-based benchmarks that collapse the hybrid action space into a single type: one discretizes the continuous hovering-location actions, while the other relaxes the discrete sensor-group selection (Fig. \ref{fig:action_ablation}). All methods use the same CMDP, penalty-barrier objective, dual-critic architecture, system parameters, and training configuration. Comparing Figures~\ref{fig:action_ablation} and~\ref{fig:6} demonstrates that PBHPO provides the best AoI-energy tradeoff, particularly under tight energy constraints. At $\Gamma=55$ kJ, PBHPO achieves approximately $438$ s AoI, versus $560$ s and $584$ s for the discretization- and continuous-relaxation-based variants, respectively ($21.8\%$ and $25.0\%$ reduction). This gap is consistent with the resolution loss from discretizing continuous trajectory variables and the indirect representation of scheduling decisions under continuous relaxation. By preserving separate discrete and continuous policy branches, PBHPO avoids both issues, yielding more effective constrained learning.
}

\begin{figure}[t]
    \centering
    \includegraphics[width=0.8\linewidth]{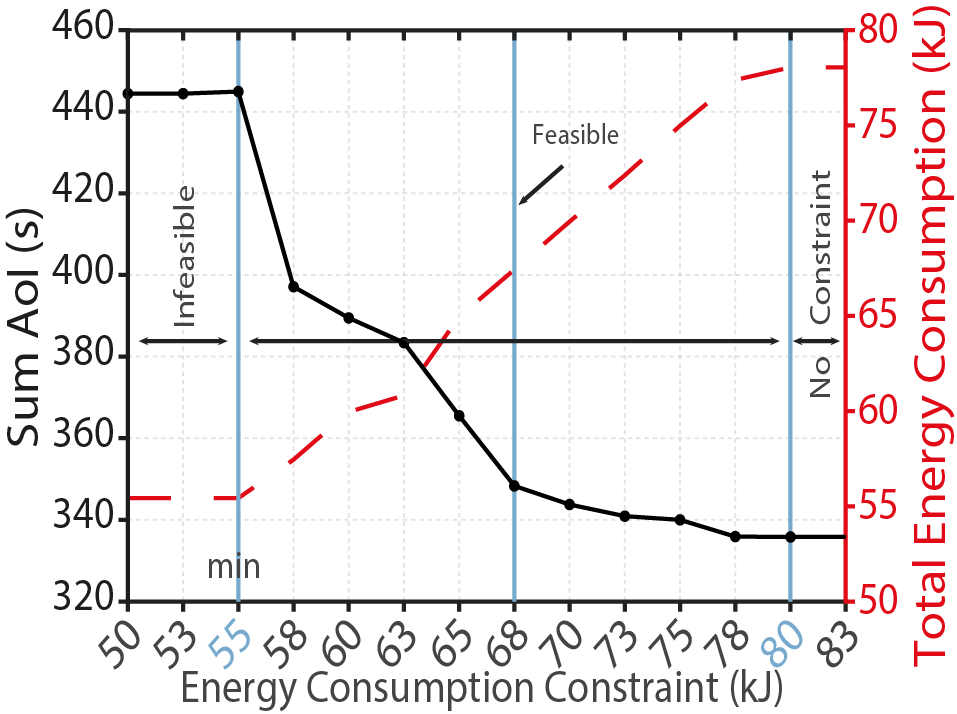}
    \caption{\added{Sum AoI and total energy consumption vs. different energy constraints $\Gamma$ from 50 to 85 kJ for packet length $\tau=$ 32 kbits in 3D using PBHPO without k-means and without a priori knowledge of sensor locations.}}
    \label{fig:unknownp}
\end{figure}

{
For the unknown sensor-location scenario, we use the separately retrained PBHPO policy described in Section~\ref{sec:cmdp}, in which sensor coordinates are excluded from the observation space.  Fig.~\ref{fig:unknownp} shows that, even without a priori sensor-location information, the proposed PBHPO framework performs close to the known-location case. Although the absence of location information leads to an approximately constant increase in AoI, the feasible region, the transition between constraint-active and unconstrained regimes, and the resulting AoI saturation plateau remain essentially unchanged. These results demonstrate the robustness of PBHPO to the absence of prior sensor-location information.}


\begin{figure}[t]
    \centering
    \includegraphics[width=1\linewidth]{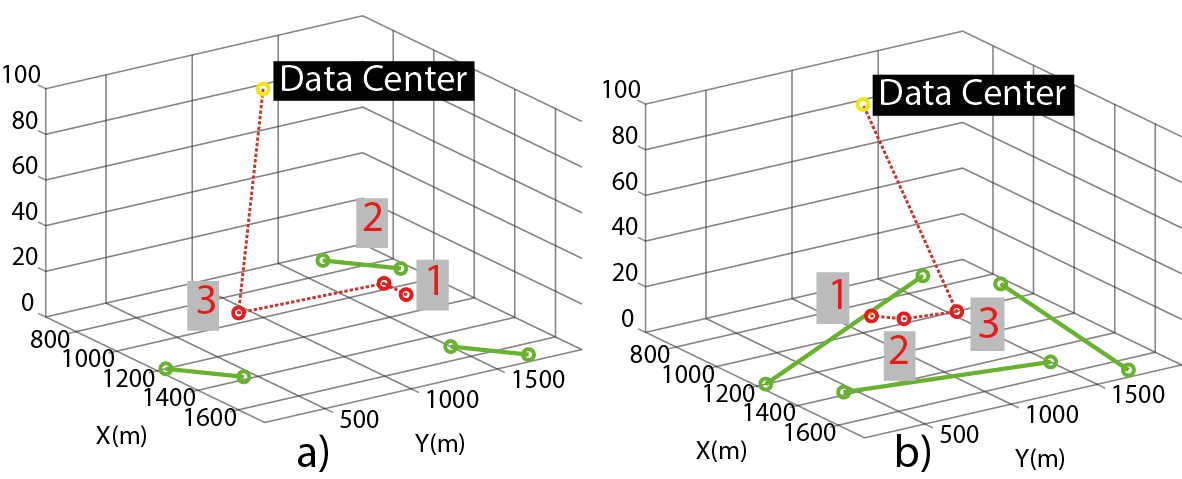}
    \vspace{-0.1in}
    \caption{UAV trajectories with and without $k$-means for 32 kbits packet length $\tau$. PBHPO is used under feasible energy constraints in 3D.}
    \label{fig:21}
\end{figure}

We also utilize the  $k$-means algorithm to boost the performance with enhanced sensor groupings in Algorithm \ref{algo:3}. Fig.~\ref{fig:21} (a) shows the optimal grouping determined using $k$-means, while Fig.~\ref{fig:21} (b) shows the groupings employed by PBHPO without using $k$-means. Both groups involve packet lengths of 32 kbits. The choice of grouping impacts the optimal trajectory, which requires the sensors to communicate with the UAV over significantly longer distances when the groupings are far apart. Consequently, suboptimal groupings result in increased communication time and higher AoI values.

\begin{figure}[t]
    \centering
    \includegraphics[width=.9\linewidth]{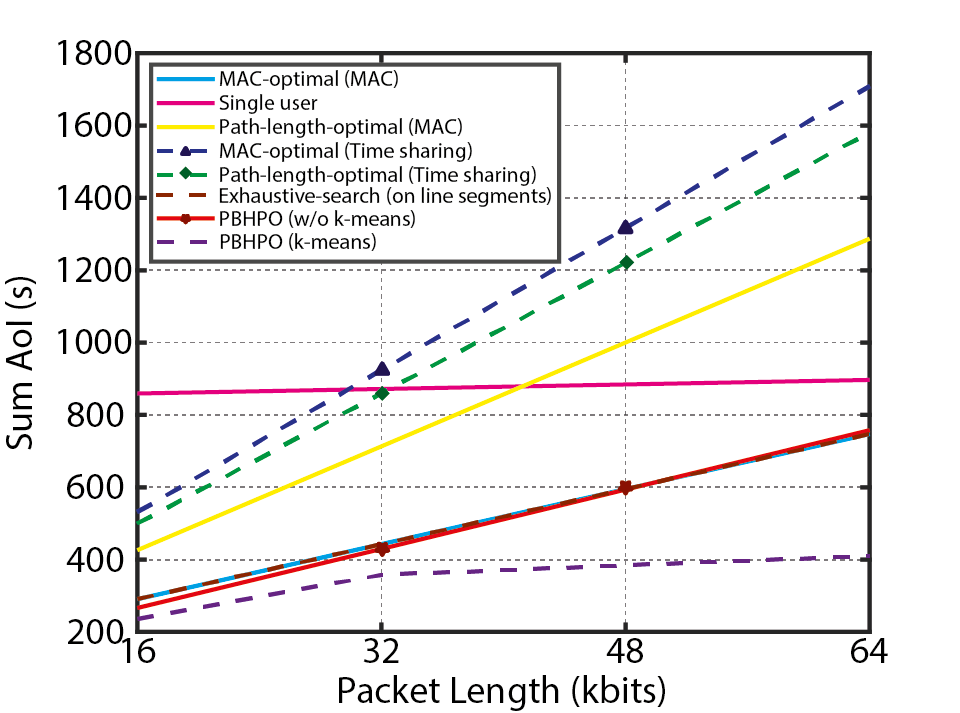}
    \vspace{-0.1in}
    \caption{Sum AoI comparison of different algorithms including $k$-means for different packet lengths $\tau$ from 16 to 64 kbits in 3D. Initially, all groupings are suboptimal. PBHPO is used under feasible energy constraints in 3D.}
    \label{fig:23}
\end{figure}

\begin{figure}[t]
    \centering
    \includegraphics[width=.9\linewidth]{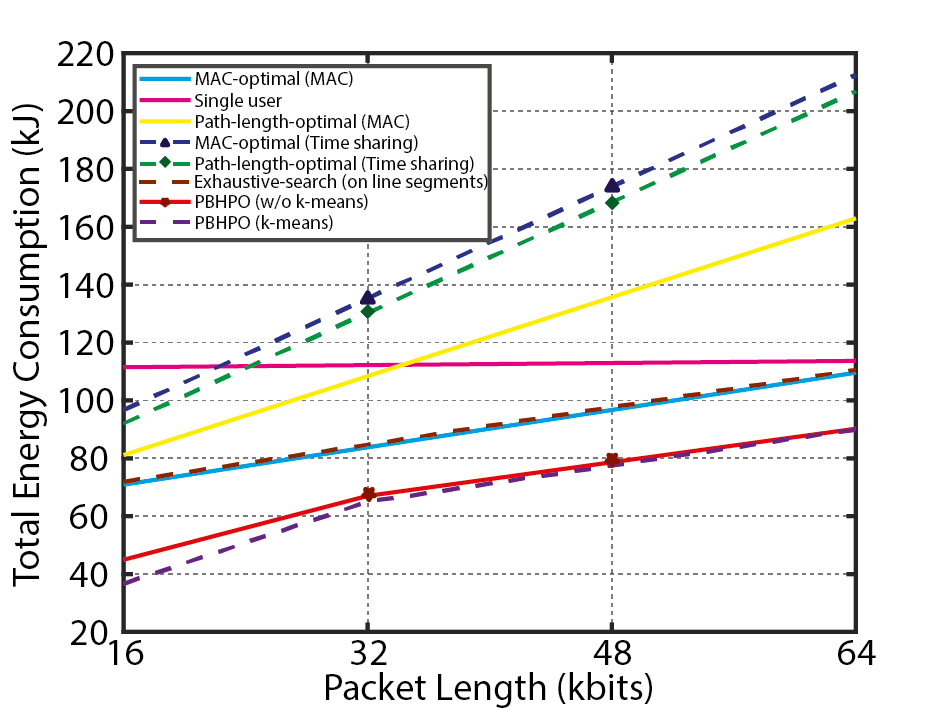}
    \vspace{-0.1in}
    \caption{Energy consumption of different algorithms including $k$-means for different packet lengths $\tau$ from 16 to 64 kbits in 3D. All initial groupings are suboptimal, and PBHPO operates under feasible energy constraints.}
    \label{fig:23_2}
\end{figure}

Fig.~\ref{fig:23} shows that other algorithms perform poorly in a predetermined suboptimal grouping. Initially, all groupings are suboptimal. Choosing the best group is left to the discretion of the algorithms. The MAC-optimal algorithm is the only one close to PBHPO's performance. The other algorithms are unable to achieve the same level of performance as PBHPO with $k$-means, which identifies the best grouping. We also experimented with different suboptimal groupings using PBHPO with $k$-means and observed that $k$-means always finds the best pairings. We can also compare the total energy consumption of a trajectory for different algorithms for suboptimal sensor groupings. As seen in Fig.~\ref{fig:23_2}, PBHPO with $k$-means gives the best result as expected due to finding an optimal grouping before finding the best trajectory. PBHPO without $k$-means gives a reasonable result even though it does not use the optimal pairings.

\begin{figure}[t]
    \centering
    \includegraphics[width=0.85\linewidth]{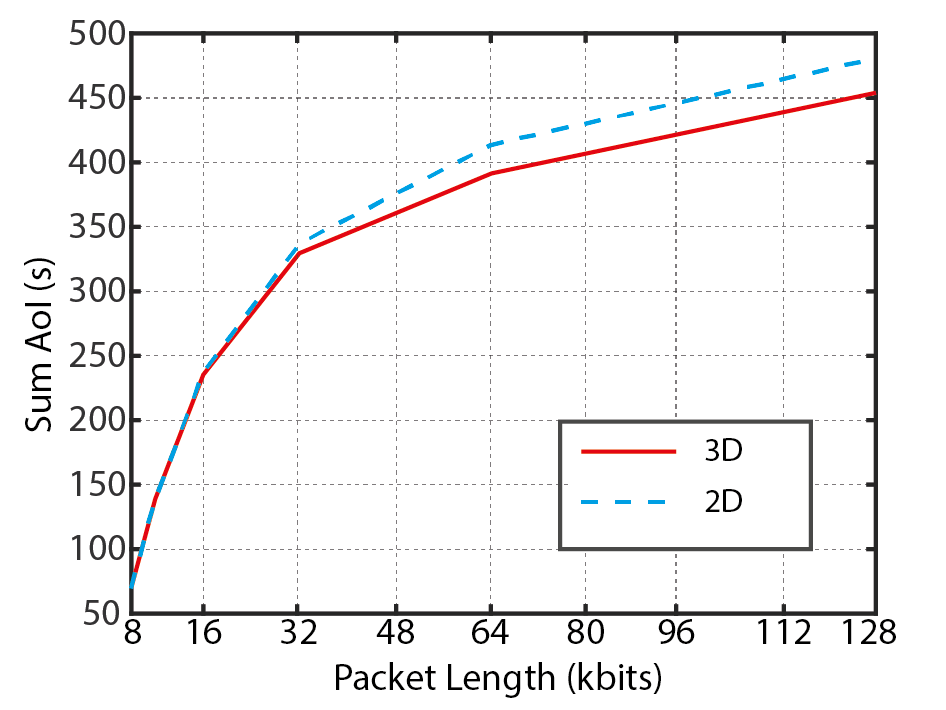}
    \vspace{-0.1in}
    \caption{Comparison between sum AoI for different packet lengths $\tau$ from 8 to 128 kbits in 2D and 3D using PBHPO without k-means and with no energy constraint.}
    \label{fig:28}
\end{figure}

\begin{figure}[t]
   \centering
   \includegraphics[width=1\linewidth]{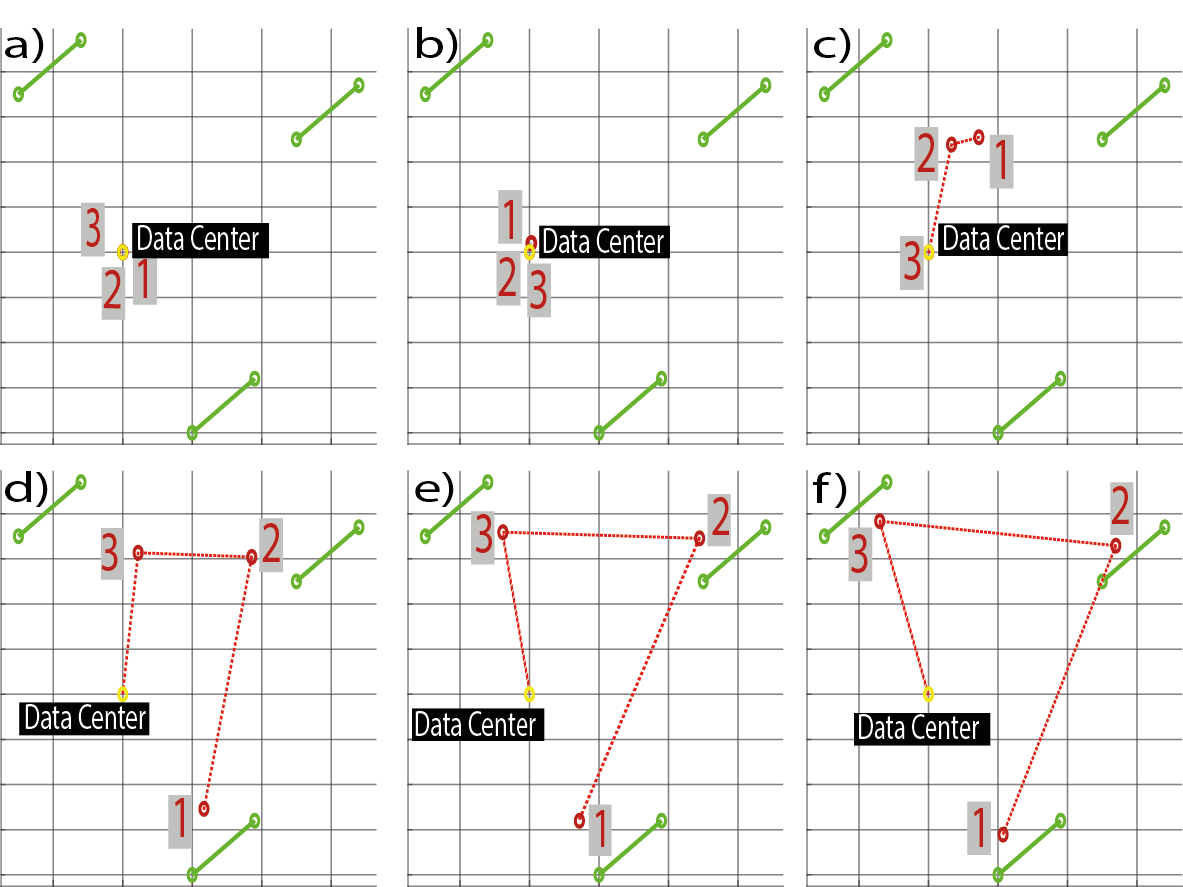}
   \caption{UAV trajectories for different packet lengths $\tau$ from 16 (a) to 128 (f) kbits in 2D using PBHPO without k-means and with no energy constraint.}
   \label{fig:32}
\end{figure}

\begin{figure}[t]
    \centering
    \includegraphics[width=1\linewidth]{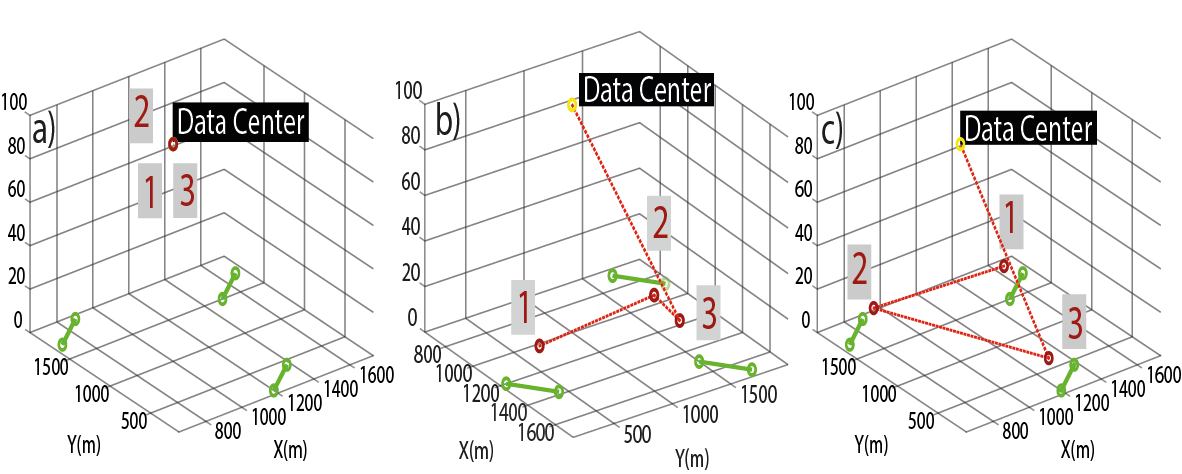}
    \caption{UAV trajectories for different packet lengths $\tau=$ 4 (a), 32 (b), 128 (c) kbits in 3D using PBHPO without k-means and with no energy constraint.}
    \label{fig:27}
\end{figure}

To determine the optimal hovering points and bring the scenario closer to real life,  we primarily focus on UAVs with 3D motion capabilities. Fig.~\ref{fig:28} illustrates the improvements over 2D motion. As observed, the 3D motion yields better results, with the performance gain increasing as the packet size $\tau$ grows. This improvement stems from the expanded action space, which incorporates movement in the z-direction, allowing for more efficient positioning. The UAV trajectories under various $\tau$ are depicted in Fig.~\ref{fig:32} and Fig.~\ref{fig:27}, for 2D and 3D movement scenarios, respectively.  The proposed algorithm compensates for the increased communication time caused by larger packet sizes by adjusting the hovering points, positioning them closer to the sensor group communicating with the UAV.


\added{

Overall, the numerical results provide insight into how key system parameters affect the performance of the proposed PBHPO framework.
As packet length $\tau$ increases, communication durations become dominant, leading to higher AoI and energy consumption; PBHPO mitigates this effect by adaptively adjusting hovering locations to reduce transmission delays.
Similarly, varying the energy constraint $\Gamma$ reveals a clear AoI-energy tradeoff: tight constraints force shorter trajectories and higher AoI, while beyond a certain threshold, relaxing $\Gamma$ yields diminishing AoI gains.
The comparison between 2D and 3D mobility further demonstrates that vertical maneuvering significantly improves performance, especially for larger packet sizes, by enabling more efficient positioning.
Finally, the inclusion of $k$-means–based sensor grouping improves both AoI and energy efficiency by reducing communication distances, highlighting the combined benefits of informed grouping and trajectory optimization. From a learning perspective, PBHPO is robust to moderate variations in its hyperparameters.
Increasing the penalty weight accelerates constraint satisfaction by emphasizing cost minimization, while smaller values lead to smoother but slower convergence.
Similarly, the entropy regularization coefficient controls the exploration-exploitation balance: higher values improve training stability, while lower values enable faster convergence; overall, these hyperparameters primarily influence convergence speed and stability rather than the final AoI performance.

}

\section{Conclusion}


We develop a learning model to minimize sum AoI in energy-constrained 3D UAV-assisted data collection, pairing sensors via $k$-means clustering while the UAV selects the group to visit and its 3D trajectory. We modify PPO for hybrid action spaces and employ a penalty-barrier loss to handle energy constraints efficiently. Simulation results confirm that the proposed algorithm outperforms state-of-the-art methods in sum AoI and energy efficiency, while illustrating the AoI-energy tradeoff and benefits of 3D mobility. {Future work will consider multiple users in each group with multiple UAVs and real-world channel models.}

\bibliographystyle{ieeetr} 
\bibliography{references} 

\end{document}